\documentclass[twocolumn,showpacs,preprintnumbers,nofootinbib,prd,
superscriptaddress,10pt]{revtex4-2}

\pdfoutput=1

\usepackage{amsmath,amssymb}
\usepackage{amsfonts}
\usepackage{cancel}
\usepackage{mathtools}
\usepackage[normalem]{ulem}
\usepackage{textcomp}
\usepackage{enumitem}
\usepackage{bm}
\usepackage{bbm}
\usepackage{afterpage}
\usepackage{graphicx}
\usepackage{enumerate}
\usepackage[caption=false]{subfig}
\graphicspath{{images}}
\usepackage{tensor}
\usepackage{hyperref}
\usepackage{tabularx}
\usepackage{longtable}
\usepackage{makecell}
\usepackage{multirow}
\usepackage{booktabs}
\usepackage{soul}
\usepackage{layouts}
\usepackage[usenames,dvipsnames]{xcolor}
\usepackage[utf8]{inputenc}
\usepackage{rotating}
\usepackage{blindtext}
\usepackage{siunitx}
\usepackage{orcidlink}

\begin{document}

\begin{abstract}

In the coming years, gravitational-wave (GW) data analysis will continue to transform our understanding of astrophysics and cosmology as the LIGO-Virgo-KAGRA collaboration upgrades its current ground-based detectors. Nonetheless, the GW field will undergo a paradigm shift as we move from noise-dominated datasets to signal-dominated ones, as current detectors improve their sensitivity and new ones are added. To stress-test future data analysis algorithms, there is growing interest in constructing controlled datasets, known as mock data challenges (MDCs), as testbeds for the novel technologies being explored. Fully capturing the complexity of real detector data is challenging, as we need to include realistic examples of non-Gaussian transient burst noise, also known as glitches, by separating them from non-structured detector data. For its posterior inclusion in MDCs, real detector data must be characterized, which is computationally intensive. In this work, we systematically investigate the effectiveness and limitations of rapid, inexpensive statistical hypothesis testing in the time-amplitude domain using statistical tests of Gaussianity. In particular, we employ the Shapiro-Wilk, Anderson-Darling, Lilliefors, Jarque-Bera and D'Agostino-Pearson normal tests. We observe that the usefulness of Gaussianity testing as a data quality measure depends heavily on glitch morphology and its statistical characteristics. Future approaches to data quality could combine Gaussianity testing with other data characteristics. 

\end{abstract}

 \title{Limits and capabilities of time-domain Gaussianity testing in real gravitational-wave detector data}
	\author{Ashish Thomas \surname{Mathew} \orcidlink{0009-0008-3307-0095}}
		\email[Corresponding Author: ]{amathew@umassd.edu}
        \affiliation{Department of Physics, University of Massachusetts, Dartmouth, MA 02747, USA}
		\affiliation{Center for Scientific Computing and Data Science Research, University of Massachusetts, Dartmouth, MA 02747, USA}
    \author{Melissa \surname{Lopez} \orcidlink{0000-0003-0301-3598}}
        \affiliation{Nikhef, Science Park 105, 1098 XG, Amsterdam, The Netherlands}
        \affiliation{Institute for Gravitational and Subatomic Physics (GRASP), Utrecht University, Princetonplein 1, 3584 CC Utrecht, The Netherlands}
	\author{Sarah \surname{Caudill} \orcidlink{0000-0002-8927-6673}}
		\affiliation{Department of Physics, University of Massachusetts, Dartmouth, MA 02747, USA}
		\affiliation{Center for Scientific Computing and Data Science Research, University of Massachusetts, Dartmouth, MA 02747, USA}
	\maketitle

\section{Introduction}\label{Introduction}

In 2015, the Advanced Laser Interferometer Gravitational-Wave Observatory (LIGO) \cite{LIGOScientific:2014pky} observed the direct emission of gravitational waves (GW) from a binary black hole merger for the first time \cite{Abbott_LIGO_2016}. Since then, GW interferometers have greatly improved their sensitivity, with over $300$ GW events detected to date \cite{collaboration_gwtc-1_2019, abbott_gwtc-2_2021, collaboration_gwtc-3_2023, LIGOScientific:2025slb, gwtc_5}. One of the most prominent candidates is GW170817: the first GW signal from a binary neutron star, which, together with the detections of the Fermi Gamma-Ray-Burst Monitor (Fermi-GBM) \cite{meegan2009fermi} and the INTEGRAL satellite \cite{savchenko2017integral}, initiated the era of multi-messenger astronomy with GWs~\cite{TheLIGOScientific:2017qsa, LIGOScientific:2017zic, abbott2019low, abbott2017multi, akcay2019forecasting}. GW170817 was initially registered in low-latency, based on a single-detector analysis of LIGO Hanford data. However, a rapid re-analysis showed that the signal was also present in LIGO Livingston, but masked by a loud non-Gaussian transient burst noise, which was from a class of glitches known as ``Extremely Loud" glitches \cite{Glanzer:2022avx,bahaadini2018machine}. This posed an added challenge: mitigating the glitch's effect in the data for subsequent analysis \cite{PhysRevD.104.063034} and follow-up with electromagnetic telescopes \cite{Pankow_2018}.

The example of GW170817 shows that while GW interferometers have exquisite detection sensitivity, they are susceptible to several sources of noise, and glitches are among the most problematic \cite{LIGO:2021ppb, LIGO:2024kkz, glanzer2026ligodetectorcharacterizationsecond}. Glitches are broadband in nature, have typical durations of sub-seconds, and can be caused by environmental or instrumental factors, although in many cases the origin remains unknown \cite{Cabero:2019orq}. Glitches are abundant: during the first half of the third observing run (O3a) LIGO Hanford (H1) and LIGO Livingston (L1) recorded glitches rates of $0.29\text{ min}^{-1}$ and $1.10\text{ min}^{-1}$ respectively, which rose to $0.32\text{ min}^{-1}$ and $1.17\text{ min}^{-1}$ during the second half  \cite{collaboration_gwtc-3_2023}. Due to these characteristics, glitches can reduce the amount of analyzable data, increase the noise floor, produce false positives, affect the estimation of the detector power spectral density, and reduce candidate significance in searches for short- and long-lived GW signals \cite{abbott2018effects, KAGRA:2022dwb,Steltner:2023cfk, KAGRA:2021kbb}. 

The field of GW will evolve toward even greater discovery potential with improvements to current detectors \cite{Abbott2020Prospects} and the construction of third-generation interferometers, such as the Einstein Telescope \cite{ Punturo:2010zz}, the Cosmic Explorer \cite{Reitze:2019iox}, and the Laser Interferometer Space Antenna (LISA) \cite{2017arXiv170200786A}. GW experiments will shift from being noise-dominated to signal-dominated, posing novel computational challenges. To test novel algorithms that could potentially overcome these challenges, there has been growing interest in producing controlled data sets, known as \textit{mock data challenges} (MDCs) \cite{Arnaud2007An, Baghi:2022ucj, Schafer2022MLGWSC-1:, Tenorio:2025vxv}. 
 
While not their sole purpose, MDCs serve to demonstrate the science readiness of GW experiments, provide a common
ground to foster the development of data analysis algorithms, and stress-test existing data analysis tools for a deeper understanding of their performance, lowering biases, and avoiding missing relevant science.
MDCs provide a controlled environment, often simulating detector data alongside a breadth of GW signals, or utilizing existing detector data when available. However, MDCs produced with simulated detector noise typically use PSD reweighting, without including realistic glitch populations or time-dependent glitch rates.
Furthermore, MDCs produced with real detector noise do not test algorithms against varied glitch rates, utilizing the realization of LVK detectors solely.  Thus, creating  MDCs to closely emulate real detector noise is fundamental to improving GW data analysis.

A first step towards creating reliable MDCs that represents with fidelity real detector noise is to include glitches with high fidelity, \textit{i.e.} fast and cheap generation of synthetic glitches whose statistical properties closely match those of the real data distribution. There are various emerging technologies that allow the generation of glitch signals to enable glitch injections in a similar fashion to GW injections. For instance, it is possible to model glitches mathematically, given \textit{a priori} knowledge of their production mechanism \cite{Tolley:2023umc}, or to develop a model that mimics their principal characteristics using a few parameters \cite{Bondarescu:2023jcx}. Another interesting option is to employ generative artificial intelligence \cite{Cuoco_2021} to learn the underlying distribution of
glitches in a data-driven fashion, either in time \cite{Lopez:2022lkd, Lopez:2022dho, Dooney:2022arh, Dooney:2024pvt} or time-frequency domain \cite{Powell:2022pcg, Yan:2022spw}. Learning the distribution of glitches is data-intensive, requiring rapid quality-assessment protocols to ensure high-fidelity and diverse datasets at scale. Furthermore, with regard to the inclusion of glitches in MDCs, both approaches need to answer a fundamental question: \textit{how to distinguish between glitch contributions and the underlying background noise in the input data?} 

The strain data from LIGO is inherently non-Gaussian and non-stationary \cite{LIGOScientific:2019hgc}. {These directly reduce the search sensitivity where excess large-amplitude deviations bias the standard matched-filter and cross-correlation statistics \cite{PhysRevD.65.122002}, and variations in the PSD inflate the high SNR tails of the noise background \cite{PhysRevD.104.063034}}. This is attributed to fundamental noise that cannot be reduced without a major instrument upgrade, such as thermal noise and quantum noise, along with technical and environmental sources of noise \cite{Hild_2012, Tiwari_2015, Davis_2019}. These affect the statistical properties of the background detector noise over the whole time frame of the detection run. Over time windows up to a few seconds \cite{Edy:2021par}, the whitened background detector noise shows minimal fluctuation, and could be stationary and Gaussian. When subtracting a glitch from the detector data \cite{Davis_2022, PhysRevD.106.042006}, we could assume that a reliable glitch model would yield an approximately Gaussian residual due to their short time scale. Thus, the Gaussianity of the residual can be interpreted as having obtained a reliable glitch model for subsequent MDCs generation.
In this work, we redefine our previous question as follows: \textit{Is the given segment of GW detector data time series non-Gaussian?} as a first step towards finding reliable glitch models. Here, we systematically study the limitations of statistical hypothesis testing in the \textit{time–amplitude} domain, bypassing expensive pre-processing steps, using real L1 data from the third observing run (O3). 

This paper is organized as follows: Section \ref{RelatedWork} reviews the existing approaches to solve this question from a statistical point of view. Section \ref{Data} describes the properties and quality of the time series data used in this study. Section \ref{Methods} formulates our hypothesis testing and describes the statistical tests of Gaussianity and metrics employed \footnote{The code for this paper is accessible at \url{https://github.com/ashishmathew0297/gaussianity-testing-for-real-gw-data}}. The experimental procedures and results are presented in Section \ref{Results}, followed by Section \ref{Discussion}, which discusses the implications of our findings. Finally, Section \ref{Conclusions} summarizes the results of our experiments and discusses the strengths and limitations of the methods used, as well as potential avenues for future work.

\section{Related work}\label{RelatedWork}

Several studies have attempted to statistically test Gaussianity using the \textit{frequency} and \textit{time-frequency} domain input data, a unifying characteristic of these being the conversion of the input time series into these representations before further analysis. In this section, we study three different methods used to generate these representations and their applications. These include two transformations that are based on the Q-transform and its variant, and one that uses the Fast Fourier Transform (FFT)~\cite{LIGO:2021ppb, Chatterji2005, chatterji_multiresolution_2004, Zevin_2017, soni2023qoqqtransformbasedtest}. These transformations, though useful in providing different representations of the non-Gaussian features, introduce more computational costs when applied to large numbers of time series realizations, as is seen when constructing large, high-fidelity and diverse datasets for MDCs. Hence, we focus on working directly in the time-domain to assess whether direct analysis of the amplitudes are effective as a less computationally expensive alternative. In this section, we revisit the fundamentals of these works and compare the computational complexity and execution times of their transformations.

The first of the three  transformations we look at is the FFT. This is the most efficient of the three methods we are considering, and is used to convert time series data into the frequency domain. It operates at a time complexity of $O(N\log{N})$, also known as log-linear complexity. The rate of increase of the execution time with input size remains close to, but slower than, linear scaling due to the relatively slower increase in the value of the $\log N$ factor.

The FFT is used in \cite{Yamamura:2024vka} to compute the one sided power spectral density (PSD) of input time series segments. The mean of the PSDs is then calculated across the segments and used to calculate the Rayleigh statistic $R(f)$, which is compared against $10^7$ simulated background-noise samples to obtain p-values. These p-values are used to determine whether the simulated samples are Gaussian or not.

The Q-transform \cite{Brown1991} is a windowed Fourier transform where the duration of the window has an exponential dependence on the frequency. It first uses the FFT to decompose the sample time series into localized time-frequency representations determined by a quality factor $Q = f/\Delta f$, which controls the tradeoff between the time and frequency resolution. For each Q-plane, the signal is evaluated over logarithmically spaced tiles of the time-frequency plane by scanning across a range of Q values and frequencies. Each of the generated tiles is referred to as a \textit{Q-tile}. The FFT allows the projections to be computed efficiently, and the squared magnitude of each projection gives us the tile energy for each Q-tile and frequency. The tile with the highest energy yield is then found across all the Q planes and frequencies, and the Q-plane containing that tile is returned. This gives us a \textit{Q-Gram}. The Q-gram is interpolated over the range of time and frequency samples to obtain the Q-Transform.

Taking $N$ to be the total number of samples in the time series data, $P_Q$ the logarithmic scaling factor based on the number of Q-planes evaluated, $P_f$ the logarithmic scaling factor of the frequencies per plane, $T_\text{out}$ to be the number of time samples, and $f_\text{out}$ the range of frequencies, this gives us a rough estimate of the total time complexity as

\begin{equation}
O(N \log N \cdot (1 + P_Q \cdot P_f)) + O(T_{\text{out}} \cdot f_{\text{out}}).
\label{eq:}
\end{equation}

\noindent where, $P_Q \propto \log(Q_{\text{max}}/Q_{\text{min}})$ and $P_f \propto \log(f_{\text{max}}/f_{\text{min}})$.

In \cite{Macas:2023zdu}, a marginalized mixture model with a Hamiltonian Monte Carlo ``No-U-Turn" sampler (NUTS) \cite{hoffman2011nouturnsampler} is applied to the Q-transform of the time series data to efficiently recover the parameters of the Gaussian and non-Gaussian components. This approach assumes that for Gaussian data, the average power of the Q-tiles is equal to 1, and any non-Gaussian time series data is a mixture of a Gaussian time series following a $\chi^2$ distribution and a non-Gaussian time series having an unknown distribution. This method is implemented on real detector data from L1 in O3, particularly for GW200129, and on scattered-light noise from Jan 6, 2020 \cite{Payne:2022spz, Soni_2021}.

\cite{liang2026residualtestgravitationalwavetransient} uses three goodness-of-fit tests to detect deviations from Gaussianity in residuals left behind after subtracting the best-fit GW waveform model from detector noise. This work uses the chi-squared ($\chi^2$) test, the Kolmogorov-Smirnov test and the Anderson-Darling test on the normalized Q-transform energies of the residual noise to determine whether it is statistically consistent with instrument noise using events from the second part of O3. All the three tests produced p-values above the threshold of 0.04, indicating consistency with instrumental noise, but were less sensitive than the Bayeswave \cite{Cornish_2015} method employed in \cite{LIGOScientific:2021sio}.

In \cite{vazsonyi_identifying_2023}, the Q-gram is used to create time-frequency spectrograms and assess the Gaussianity of the input data. Under the Gaussian noise hypothesis, the distribution of energy tiles in the Q-gram follows an exponential distribution given by

\begin{equation}   
P(\epsilon > \epsilon[m,k]) \propto \exp{(-\epsilon[m,k])/\mu_k}, 
\end{equation}

\noindent where $\mu_k$ is the mean tile energy at frequency $k$, and $m$ is related to the time of the event from discretizing the Q-transform. With $A$ and $t$ as learnable parameters, the sample energy distribution for a tile with energy $\epsilon$ is fit as follows,

\begin{equation}
    P(\epsilon) = Ae^{-\epsilon t}.
    \label{eq:energy_fit}
\end{equation}

A p-value is computed comparing the observed and expected Q-tile distributions. This test was applied to simulated GW signals injected into simulated backgrounds, as well as simulated and real GW signals in real detector noise from O1 to O3.

\begin{figure}[h!]
    \centering
    \includegraphics[width=0.52\textwidth]{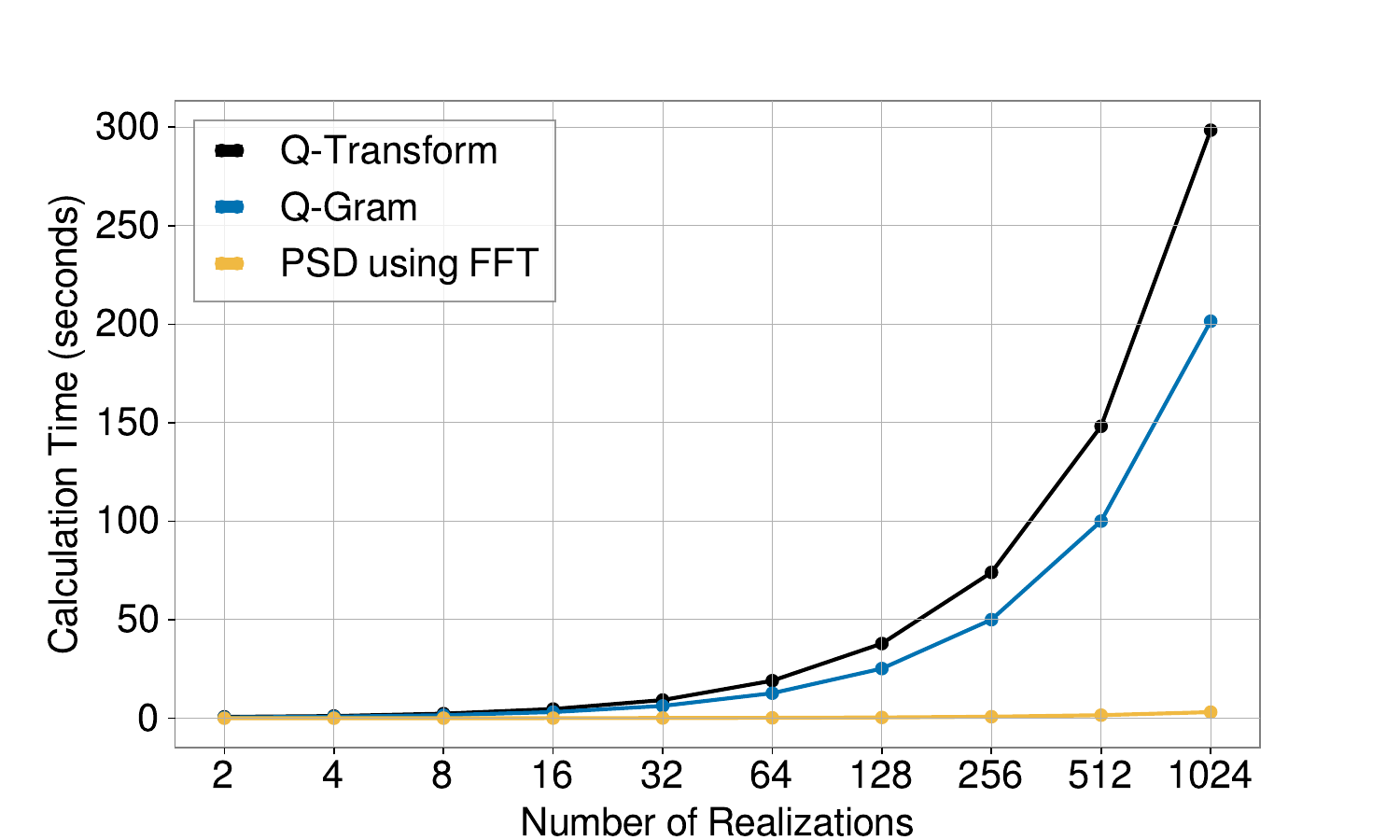}
    \caption{{Comparison of the CPU time in seconds taken to perform three different frequency domain transformations, against the number of samples. These transforms were applied to 4-second samples of whitened time series data from the Gravitational-Wave Open Science Centre (GWOSC) database \cite{Abbott_2023} sampled at 4096 Hz.}}
    \label{fig:speed_comparisons}
\end{figure}

To evaluate the computational cost of these transformations, we performed a timing study\footnote{For each realization, the computation time was measured using Python's \texttt{time} package by recording the process time immediately before and after applying the corresponding transformation to the data. All computations were performed in a JupyterLab instance running on a node equipped with two Intel Xeon E5-2698 v4 processors and 512 GB of RAM.} by applying them to randomly selected 4 second realizations of time series data from the L1 detector during the O3a run. The time series realizations were sampled at 4096 Hz and retrieved using the \texttt{GWPy} package. The Q-transform, Q-gram, and FFT of these samples were also computed using their respective \texttt{GWPy} implementations. This procedure was repeated for batches containing $n=2,4,8,\ldots,1024$ realizations, with the individual calculation times being added up for each value of $n$.

\begin{figure*}[htbp!]   
    \centering
    \includegraphics[width=0.8\textwidth, keepaspectratio]{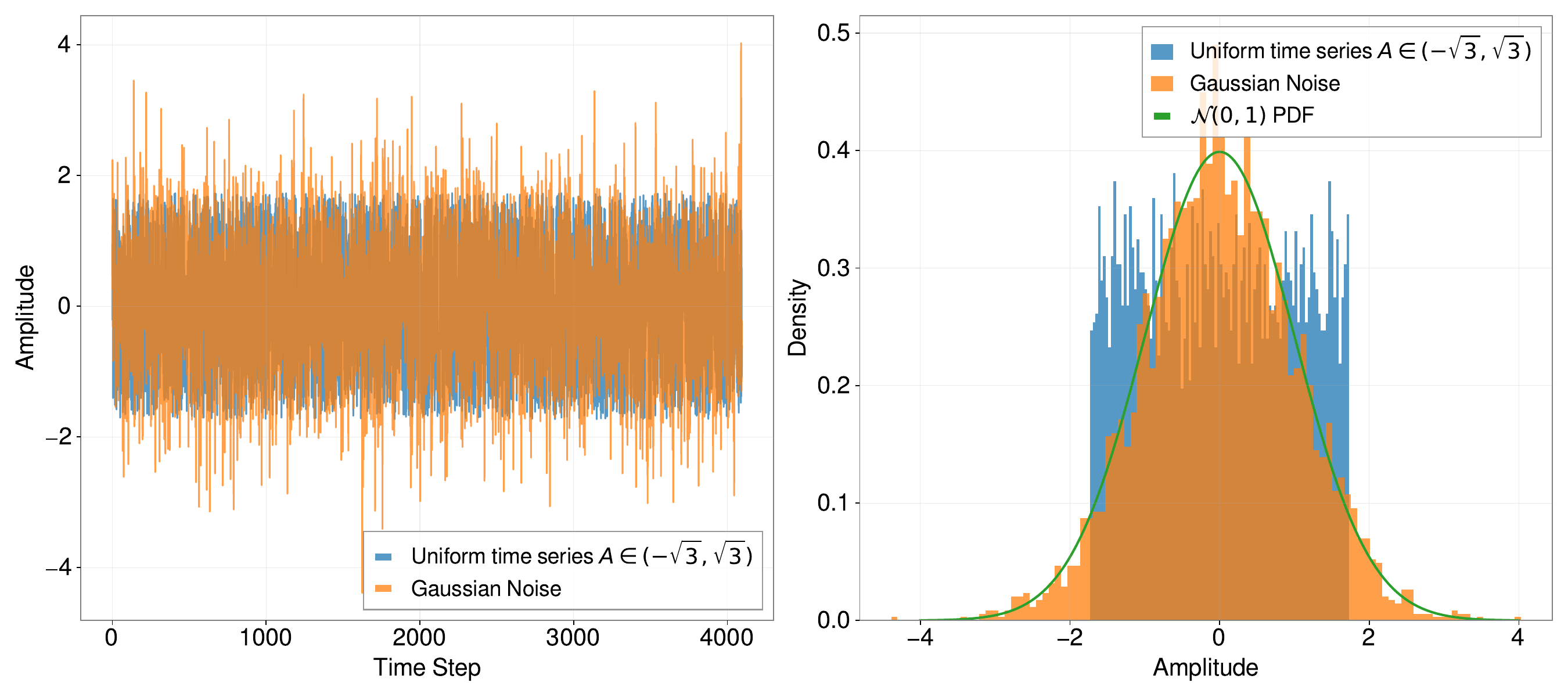}
    \caption{Comparison of a time series with uniformly distributed amplitudes (A) between $-\sqrt{3}$ and $\sqrt{3}$ and a time series with a Gaussian amplitude distribution. Note that despite both having a zero mean and uniform variance, the time series with uniformly distributed amplitudes is non-Gaussian. Claude Opus 5.5 was used to suggest code for this figure, which was manually edited and reviewed by A.T.M..}
\label{fig:whitening_example}
\end{figure*}

Fig. \ref{fig:speed_comparisons} shows the results of this study while Table \ref{tab:comparison} shows the rough time complexity of these transformations along with the approximate CPU hours elapsed when these transforms are applied to $10^5$ time series realizations. Both the Q-transform and Q-gram exhibit significantly higher latency in comparison to the standard FFT when not parallelized with a GPU. This stems from the additional computational overhead of their processes implemented along with the FFT. This computational burden makes real-time analyses of the data difficult, hence posing a need for a more efficient alternative. In our proposed framework, we operate directly on the time-amplitude domain, thereby avoiding the costs of the transformations.

\begin{table}[]

\centering
\begin{tabular}{ccc}
\toprule
\textit{Method} & \textit{Complexity} & \textit{CPU hours} \\ 
\midrule
FFT 
& $O(N \log N)$ 
& {0.08}\\

Q-transform 
& \begin{tabular}[t]{@{}l@{}}
$O(N \log N \cdot (1 + P_Q \cdot P_f))$ \\
$+ O(T_{\text{out}} \cdot f_{\text{out}})$ \\
\end{tabular}
& {7.9} \\

Q-gram 
& $O(N \log N \cdot (1 + P_Q \cdot P_f))$
& {5.3} \\ 
\bottomrule
\end{tabular}
\caption{Complexity and CPU hours required for each method to process $10^5$ 4-second long time series realizations.}
\label{tab:comparison}
\end{table}

\section{Dataset}\label{Data}

\subsection{Whitening}
\label{sec:whiten}

The core assumption of this work is that the distribution $D$ follows a Gaussian distribution in the absence of glitches. However, GW detector output, known as colored detector noise, is far from Gaussian. Standard GW data analysis usually performs \textit{whitening}: a procedure where the input data is transformed to be delta-correlated with zero mean and uniform variance, removing all the correlations of the noise \cite{LIGOScientific:2019hgc}. This does not necessarily mean that the data is Gaussian. A time series, with a zero mean and uniform variance can still exhibit properties of a non-Gaussian distribution, while a time series with a Gaussian distribution of amplitudes can possess an arbitrary covariance. Figure \ref{fig:whitening_example} demonstrates this for the case of two time series where one has its amplitudes sampled from a random Gaussian distribution and the other is uniformly sampled between $-\sqrt{3}$ to $\sqrt{3}$. Both distributions have a unit variance and a zero mean, however the uniform distribution does not exhibit the shape or properties of a Gaussian distribution. Hence, whitening the data does not necessarily make a time series Gaussian. Mathematically, the whitening operation is given by

\begin{equation}
\tilde{d}_{w}(f) = \frac{\tilde{d}(f)}{S_{n}^{1/2}(f)},
\end{equation}

\noindent where $\tilde{d}$ and $\tilde{d}_{w}(f)$ are the Fourier transforms of the colored and whitened data, respectively. A key component of the whitening procedure is the power-spectral density (PSD) estimation $S_{n}^{1/2}(f)$. While there is extensive discussion on the proper estimation of the PSD accounting for its uncertainty in the context of parameter estimation \cite{Talbot:2020auc, Chatziioannou:2019zvs}, here we intend to obtain a fast estimate of the Gaussianity of the data. Therefore, we utilize the PSD estimation from \texttt{GWPy}. In particular, we use the median method\footnote{We utilize the Welch estimate \cite{Welch:1967oth} with median averaging through the built-in \texttt{whiten()} function  from \texttt{GWPy}  \cite{gwpy}. We use an FFT integration length \texttt{fftlength } = $4\,$s, and an \texttt{overlap} $= 2\,$s.}, rather than the mean, since it is more robust towards outliers present in the data, e.g. glitches \cite{Allen:2005fk}. We also note that we perform an ``on-source" estimation of the PSD, i.e. we estimate the PSD using the same data where a signal is present. Although the on-source PSD estimate is biased in the presence of a glitch, it will still deviate from Gaussianity.

\begin{figure}[h]
    \centering
    \includegraphics[width=0.43\textwidth]{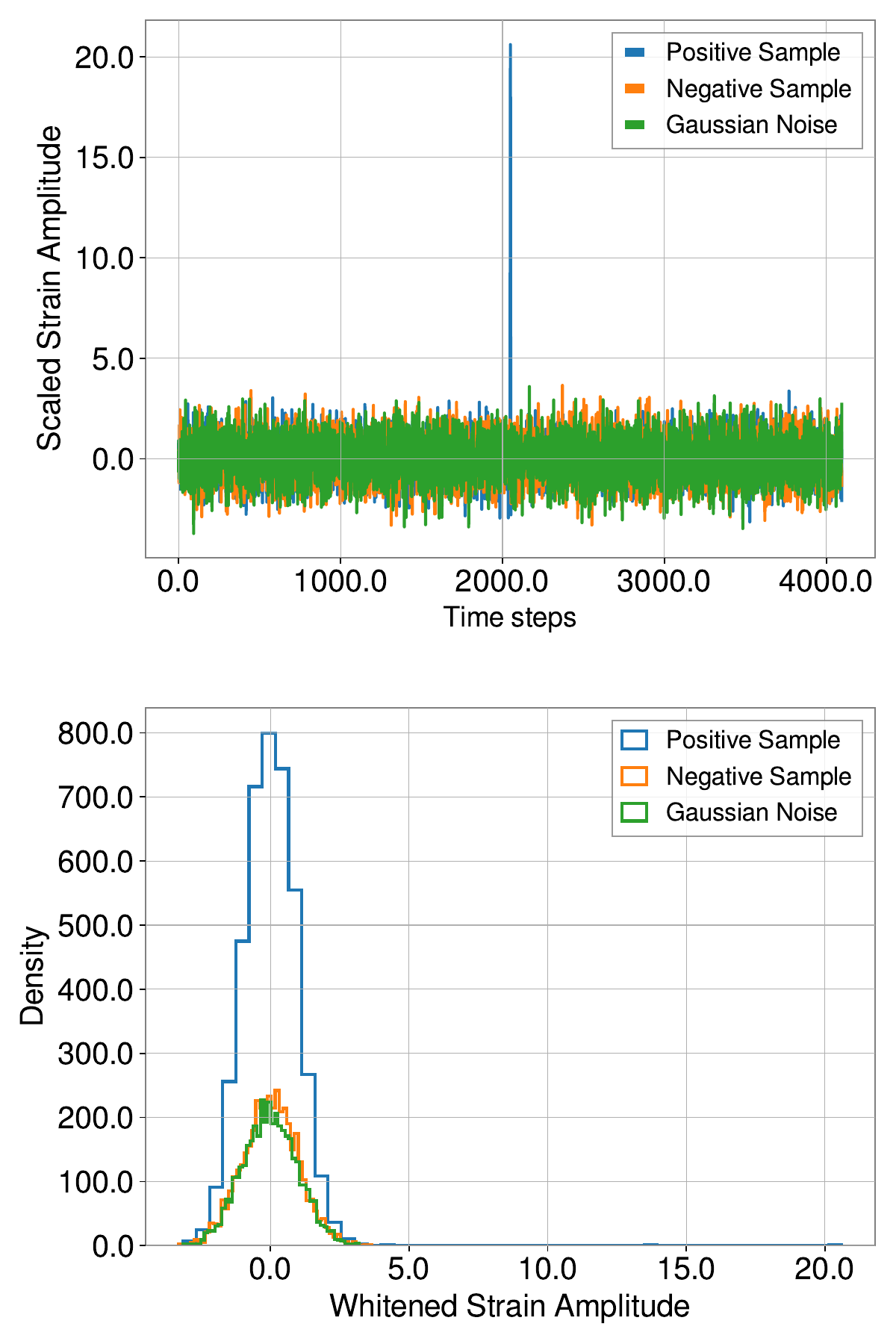}
    \caption{Time series (top panel) and amplitude density distribution (bottom panel) of a randomly selected sample containing a glitch (Positive Sample) and unstructured detector noise (Negative Sample) compared to a pure Gaussian $\mathcal{N}(0,1)$.}
    \label{fig:clean_signal_vs_gaussian}
\end{figure}

As whitening highlights the amplitude of a glitch, we expect that a positive example, where we know a glitch is present, would have heavier tails than a negative example, where we know that there is no signal. For illustration, in Fig. \ref{fig:clean_signal_vs_gaussian} we plot the whitened time series and corresponding amplitude distributions for a randomly selected example of a glitch and  unstructured detector noise compared with those for a theoretical normal distribution $\mathcal{N}(0,1)$. We specify the main characteristics of the Negative and Positive class in the following sections.

\subsection{Negative class}\label{Cleandata}

We define the negative class as samples for which the statistical tests label the time series data as Gaussian. To test the performance of our statistical test we construct three different data sets as presented in Table \ref{tab:clean_classes}, and in the following we describe them in detail.

Before utilizing real detector data, we require a ground truth dataset to primarily determine the validity and accuracy of the statistical tests. For this, we construct two simulated datasets. The first dataset, labeled as \textit{Gaussian Noise}, is a set of {time series realizations whose amplitudes are randomly sampled from a Gaussian distribution generated} using NumPy's \texttt{random.normal()} function. We create time series of $20$ seconds at $4096$ Hz sampling rate, and use each one to estimate their PSD and whiten as described in \ref{sec:whiten}. We then crop out $1$ second from the beginning and end of the time series to eliminate border effects from the whitening process. The resulting time series realizations are then divided into $1$ second segments to use separately as inputs to our statistical tests. This dataset's purpose is to verify the behavior of our tests when working with noise whose amplitudes are sampled from a Gaussinan distribution.

For the second reference dataset, labeled as \textit{Simulated\_O3\_L1}, we use the estimated PSD from the first three months of O3 in L1\footnote{The PSD publicly available at \url{https://dcc.ligo.org/LIGO-T2000012/public}.} to generate simulated realizations of colored Gaussian noise using the PyCBC \cite{alex_nitz_2024_10473621} software package. This dataset helps us understand the expected behavior of the tests when applied to data with noise characteristics similar to real detector noise and compare it with their behavior on the Gaussian noise realizations. Note that we whiten and crop the resulting time series, using the same steps as before to create our reference dataset.

\begin{table}[h!]
    \centering
    \begin{tabular}{llr}
    \toprule
    Class Label & {Source} & Count \\
    \midrule
    Gaussian Noise & Generated using NumPy & 8500 \\
    Simulated\_O3\_L1 & Simulated from L1's O3 PSD & 5015 \\
    Detector Noise & Real detector data from O3a & 114114 \\
    \bottomrule
    \end{tabular}
    \caption{{The number of time series realizations for different data sets of the negative class. Note that simulated and real data correspond to LIGO Livingston (L1) during the O3a run.}}
    \label{tab:clean_classes}
\end{table}

For the real detector noise, labelled as the \textit{Detector Noise} dataset, we utilize the \texttt{Omicron} algorithm \cite{robinet2016omicron} to identify negative class samples. \texttt{Omicron} is designed to find excess power in time series data using the Q-transform\cite{Brown1991, robinet2016omicron}. To identify time segments during which no glitches are present in the data, we consider the time gaps outside of the \texttt{Omicron} alert or \textit{trigger} segments. We select time segments between $7$ to $30$ seconds long with a minimum of $7$ seconds to ensure that whitening artifacts do not encroach upon the structure of the time series, and a maximum of $30$ seconds to help avoid neighboring glitches in the {detector noise} samples. To further ensure that {the selected time series segments do not contain glitch content}, after identifying \texttt{Omicron}  times, we apply a second selection step by applying the Gaussianity test developed in \cite{vazsonyi_identifying_2023}. If the output p-value is $> 0.05$, we consider the segment to be clean, and therefore Gaussian. As before, we whiten and divide the resulting segment {into 1-second time series realizations, leaving 1 second out on either ends of to avoid border effects.}.

\begin{table*}[htbp!]
    \centering
    \begin{tabular}{lccr}
    \toprule
    Glitch Class & Frequency Range & Duration & Count \\
    \midrule
    Extremely\_Loud & $10 - 500$ Hz & $5$ s & 4302 \\
    Koi\_Fish & $30 - 500$ Hz & $\sim 2.15$ s & 4255 \\ 
    Repeating\_Blips & $30 - 250$ Hz & $0.25 - 0.50$ s & 161 \\
    Blip & $30 - 250$ Hz & $\sim 0.04$ s & 1943 \\
    Whistle & $128$ Hz and above & $\sim 2$ s and longer & 636 \\
    Violin\_Mode & $500$ Hz and its harmonics & $0.6$ s & 161 \\
    1400Ripples & $1400$ Hz & upto $0.05$ s & 2363 \\
    Tomte & $40$ Hz & $0.25$ s & 18688 \\
    Paired\_Doves & below $100$ Hz & $\sim 4$ s & 155 \\
    Blip\_Low\_Frequency & $10 - 50$ Hz & $0.04$ s & 7530 \\
    Scattered\_Light & $20 - 120$ Hz & $2 - 4$ s & 5337 \\
    Low\_Frequency\_Burst& $10 - 20$ Hz & $0.25$ s &1180 \\
    Fast\_Scattering & $20 - 60$ Hz & $0.2 - 0.3 $ s & 21378 \\
    Air\_Compressor& $50$ Hz & $\sim 0.8$ s & 364 \\
    Low\_Frequency\_Lines & below $20$ Hz & $1.5 - 2$ s & 784 \\
    Power\_Line & $60$ Hz and its harmonics & $0.2 – 0.5$ s & 1189 \\
    Scratchy & $60 - 250$ Hz & $\sim 30$ s & 203 \\
    \bottomrule
    \end{tabular}
    \caption{A per-glitch class view of the frequency ranges and durations\cite{Glanzer:2022avx, bahaadini2018machine, LIGO:2021ppb, abbott2016characterization, Davis_2020, Nuttall_2015} of glitches in LIGO Livingston (L1) during the O3a run along with the number of occurrences for each. The durations for Extremely Loud, Koi Fish, Whistle, Violin Mode, Paired Doves, Air Compressor, and Scratchy glitches were either estimated by averaging the durations of the O3a samples or loosely approximated from the cited sources. This was necessary because some glitch classes, such as air compressor glitches, being associated with anthropogenic sources, do not have fixed durations, while reliable duration estimates for other classes were not readily available in the literature.}
    \label{tab:glitch_classes}
\end{table*}

\subsection{Positive class}\label{Glitchdata}

We define the positive class as samples for which the real detector data is known to contain glitches. We select confident glitches using \textit{Gravity Spy}: a large-scale citizen-science project that combines astrophysics, machine learning, and human efforts to classify glitches in GW interferometer data using Q-transforms \cite{Zevin_2017, bahaadini2018machine, Glanzer:2022avx}. \texttt{Omicron}'s triggers are used to locate glitches in the main detector strain, and then Gravity Spy assigns a class and a confidence value if the trigger exceeds $7.5$ signal-to-noise ratio (SNR). Based on the morphological characteristics from the spectrograms, a total of 22 glitch classes were identified. From these classes, we obtain a controlled data set, using glitches with machine-learning confidence $\geq 0.9$.

While a complete description of these classes can be found in \cite{bahaadini2018machine}, in Table \ref{tab:glitch_classes} we show the counts for each class along with their known frequencies of occurrence and duration. It is evident that due to the variation in the number of glitches, the data we are dealing with is unbalanced. Due to the differences in the number of glitches within a given class and their distinct morphology, we study the performance of each statistical test for each class. Additionally, some glitches, such as 1400 Ripples, 1080 Lines, and Scattered Light, occur at specific frequency ranges. In Section \ref{Performance_Analysis}, we report the results of our tests for data with and without low- and high-frequency band-pass filtering applied.

The time series samples of the glitches are obtained at a sample rate of 4096 Hz using the \texttt{TimeSeries.fetch()} API provided by GWPy with a padding of 10 seconds on either side of each glitch's GPS time to ensure a large enough window for effective whitening. The time series samples are then whitened and cropped down to $1$ second around the glitch GPS times for use as inputs to our statistical tests.

\subsection{Data quality}

When utilizing real data, we construct a controlled data set to evaluate our hypothesis testing using real data from O3a from L1 at $4096$\,Hz sample rate \footnote{{Data has been accessed from the L1:DCS-CALIB\_STRAIN\_C01 channel using GWPy's \texttt{fetch()} function.}}. We select real data that passed Category 2 data quality flags (CAT2). CAT2 flags indicate periods of time where the data is impacted by excess noise and should be treated with caution, but can still be used as input to an astrophysical analysis \cite{LIGO:2021ppb}. Thus, data that passes CAT2 is sufficiently understood for the present work.

\section{Methods}\label{Methods}

In this section, we address the question of distinguishing transient glitches from the underlying background noise in our data\footnote{The code for the analysis in this section was author created and debugged with the help of Microsoft Copilot.}. We frame this problem as a statistical hypothesis testing problem and describe the different methodologies employed to perform and evaluate the tests.
Taking the preprocessed realizations of Negative and Positive time series data (see Sections \ref{Cleandata} and \ref{Glitchdata} for a definition), we model each of them as a set of points sampled from an unknown data distribution $D$. Our goal is to quantify the non-Gaussianity of $D$, which would significantly deviate from a theoretical Gaussian distribution. Thus, we formulate our hypothesis testing as follows,

\begin{itemize}
\item \textbf{Null Hypothesis ($H_0$):}
A given sample distribution $D$ of amplitude values is Gaussian, i.e. $D = \mathcal{N}(0, 1)$
\item \textbf{Alternative Hypothesis ($H_1$):} A given sample distribution $D$ of the amplitude values is non-Gaussian, i.e. $D \neq \mathcal{N}(0, 1)$
\end{itemize}

Here, $\mathcal{N}(0, 1)$ represents a Gaussian distribution with mean $\mu=0$ and standard deviation $\sigma=1$. Due to the nature of our null hypothesis $H_{0}$ we utilize two-sided statistical tests to compute a p-value. The p-value indicates whether the statistic rejects the null hypothesis at a significance level $\alpha$. In this work, we set $\alpha = 0.05$. The null hypothesis $H_{0}$ is \textit{rejected} in favor of the alternative hypothesis $H_{1}$ if p-value $ \leq \alpha$; otherwise, $H_{0}$ is \textit{accepted}.

\begin{table}[h!]
\begin{tabular}{cc|c|c|c}

\cline{3-4}
&  & \multicolumn{2}{c|}{\textbf{Null hypothesis $H_{0}$}}  &  \\ \cline{3-4} & & \textit{True} & \textit{False} &  \\ \cline{1-4}
\multicolumn{1}{|c|}{\multirow{2}{*}{\textbf{\begin{tabular}[c]{@{}c@{}}Test\\ result\end{tabular}}}} & \textit{Accepted} & \begin{tabular}[c]{@{}c@{}}True\\  negative (TN)\end{tabular}  & \begin{tabular}[c]{@{}c@{}}False \\ negative (FN)\end{tabular} &  \\ \cline{2-4}
\multicolumn{1}{|c|}{}                                                                                    & \textit{Rejected} & \begin{tabular}[c]{@{}c@{}}False \\ positive (FP)\end{tabular} & \begin{tabular}[c]{@{}c@{}}True\\  positive (TP)\end{tabular}  &  \\ \cline{1-4}
\end{tabular}
\caption{Confusion matrix based on the results of hypothesis testing. Columns indicate if $H_{0}$ is true or false, while rows indicate if  $H_{0}$ is accepted or rejected at $\alpha = 0.05$. } \label{tab:confusion}
\end{table}

To evaluate the ability of the Gaussianity tests to accurately reject $H_0$, we first construct a controlled data set where the presence and absence of non-Gaussianity is known \textit{a priori}, as described in Section \ref{Data}. Afterwards we can summarize the  results by constructing a confusion matrix as per Table \ref{tab:confusion}.
As the positive class is defined as a set of $D$ distributions for which we are certain of the presence of non-Gaussian noise,  the null hypothesis $H_{0}$ is false, and therefore our statistical test should reject it at the given significance level. Rejecting $H_0$ in this case is considered a \textit{
true positive
} (TP), while failing to reject $H_0$ is considered a \textit{false negative} (FN).
Similarly, the negative class is defined as a set of $D$ distributions which certainly behave as Gaussian distributions by construction. Here, the null hypothesis holds, and our statistical test should accept this null hypothesis at the given significance level. {Failure to reject $H_0$ in this case is considered a \textit{true negative} (TN), while rejecting the null hypothesis is considered a \textit{false positive} (FP)}.

For classification problems which commonly use the confusion matrix, the most fundamental metric used to evaluate model performance with the confusion matrix is accuracy, which is the proportion of correct predictions to the total number of predictions made. While accuracy does give us a high-level view of performance over all the time series realizations, it fails to provide us any information on whether the tests excel at identifying the noise floor or detecting non-Gaussianity caused by specific glitch types.
Moreover, since we have a fixed decision threshold of $\alpha = 0.05$, we have a strict binary operational point at which we decide on accepting or rejecting $H_0$. As a result, multi-threshold metrics such as the Receiver Operating Characteristic (ROC) and the Area Under the Curve (AUC) are not applicable. Here, fixing $\alpha$ allows us to treat our tests as deterministic binary classifiers.

We use the True Positive Rate (TPR) and True Negative Rate (TNR) to be direct measures of the detection and rejection rates for our tests for each label. The results for these are given in section \ref{Performance_Analysis}. The TPR measures the proportion of non-Gaussian noise realizations for which the null hypothesis $H_0$ is correctly rejected, given by

\begin{equation}
    \text{TPR} = \frac{\text{TP}}{\text{TP} + \text{FN}},
    \label{eq:TPR}
\end{equation}

\noindent while the TNR measures the proportion of Gaussian noise realizations for which $H_0$ is correctly accepted.

\begin{equation}
    \text{TNR} = \frac{\text{TN}}{\text{TN} + \text{FP}.}
    \label{eq:TNR}
\end{equation}

These metrics allow us to examine the performance on each data class and glitch label independently.

\subsection{Statistical Tests}

 To test the Gaussianity of our data, we employ five statistical tests of normality, namely the Shapiro-Wilk test, the Lilliefors test, the Anderson-Darling test, the Jarque-Bera test and D'Agostino-Pearson's normal test.  The implementation of our statistical tests on  time series data is straightforward, as the \texttt{scipy.stats}\cite{2020SciPy-NMeth} and \texttt{statsmodels}\cite{seabold2010statsmodels} packages provide dedicated functions for each. Once the time series data are obtained and conditioned, their amplitude values are directly used as inputs to the built-in test functions to obtain the relevant statistics and p-values.
 
 The aforementioned statistical tests come from three different families based on their methodology in evaluating the distributions \cite{razali2011power}.

\begin{itemize}
\item \textbf{Regression and Order Statistics Tests:} This family of tests works by analyzing the linearity of the sorted sample data against the expected theoretical quantiles of a standard normal distribution. If the sample distribution is Gaussian, the sorted data will show a strong relationship with the theoretical normal order statistics. Of the tests we study, the Shapiro-Wilk test belongs to this framework.
\item \textbf{Empirical Cumulative Distribution Function (ECDF) Tests:} ECDF tests assess non-Gaussianity by measuring the vertical difference between the sample ECDF and the theoretical cumulative distribution function (CDF) of a Gaussian distribution. Rather than looking at point estimates like mean $\mu$ and standard deviation $\sigma$, these tests evaluate goodness-of-fit over the whole time series. Since the true population parameters $\mu$ and $\sigma$ are seldom known in real-world applications, it is often necessary for the critical values of these tests to be adjusted to account for the parameter estimation bias from computing them from the distribution. From this family, we consider the Lilliefors and Anderson-Darling tests for our study.
\item \textbf{Moment-Based Tests:} Moment-based tests utilize the higher-order central moments of the distribution, namely the skewness and kurtosis, to determine the Gaussianity of a distribution. The statistics in this family are constructed by measuring the deviations of the empirical moments from the expected theoretical moments, often combining both into a single measurable quantity. Since {glitches} often introduce both asymmetry and heavy tails in the amplitude distributions, moment-based tests serve as a direct way to quantify the structural departure from the Gaussian noise floor. Out of the tests in our study, the Jarque-Bera test and D'Agostino-Pearson's normal test fall in this category.
\end{itemize}

We now describe each of these tests in detail in the following subsections.

\subsubsection{The Shapiro-Wilk Test}\label{ShapiroWilk}

The Shapiro-Wilk (SW) test \cite{Shapiro1965} is a parametric test, \textit{i.e.} it assumes the data follows a specific distribution, which in our case is a Gaussian distribution. It follows the idea of calculating a test statistic $W$ based on the ratio of the best estimate of the sample data's variance to its actual variance, detecting departures from normality due to either the \textit{skewness} or the \textit{kurtosis}. 

We assume $x_1 \le x_2 \le \cdots \le x_N$ to be ordered sample points from a distribution with sample mean $\bar{x}$. Then the test statistic $W  \in [0, 1]$ is given by

\begin{equation}
    W = \frac{(\sum\limits_{i=1}^{N} a_i x_{(i)})^2}{\sum\limits_{i=1}^{N} (x_i - \bar{x})^2},
    \label{eq:shapiro_wilk_statistic}
\end{equation}

 \noindent where $a = (a_1, \dots, a_{N})\in \mathbb{R}^N$ defined as

\begin{align}
    a = \frac{m^T V^{-1}}{||V^{-1} m||} = \frac{m^T V^{-1}}{(m^T V^{-1}V^{-1}m)^{1/2}}
    \label{eq:shapiro_wilk_constants}
\end{align}

\noindent is the optimal weight vector. Note that $m = (m_1, m_2, \ldots, m_N)$ and $m_i = \mathbb{E}[z_i]$, where $z_i$ is the $i$-th order statistic of the normal distribution $\mathcal{N}(0, 1)$. $V$ is defined as the covariance matrix of the order statistics.

The SW test, though powerful, is sensitive to the number of samples in the distribution, $N$, and may not guarantee the accurate computation of the p-value at high sample sizes. We use the \texttt{scipy.stats.shapiro()} implementation of this test which is accurate in its p-value computation for $N \leq 5000$.

\subsubsection{The Lilliefors Test}\label{Lilliefors}

 The Lilliefors test\cite{Lilliefors01061967} is a modified version of the Kolmogorov-Smirnov (KS) test, a non-parametric test of equality of probability distributions, i.e., it does not have any assumption that our distribution follows a specific type of probability distribution \cite{Kolmogorov_1951, chakravarti1967}. This test compares the shapes of the studied distributions by measuring the maximum vertical distance between the CDF of the reference distribution and the ECDF of the target distribution.

The Lilliefors test is designed to address a major flaw in the KS test. As mentioned earlier in this section, real world data is never fully specified, i.e. the exact population mean $\mu$ and standard deviation $\sigma$ are never known, and hence need to be computed from the dataset itself. The KS test requires the sample distribution to be completely specified \cite{Kolmogorov_1951}. Estimating these parameters from the data makes it such that the critical values of this test no longer hold true, making it more conservative. Hence, the KS test will rarely determine a distribution to be non-Gaussian. The Lilliefors test fixes this by adjusting the critical values to account for the effects of estimating the distribution parameters while using the exact same statistic as the KS test.

Assuming $x_1 \le x_2 \le \cdots \le x_N$ to be sample  points from a distribution with theoretical CDF $F(x)$, its ECDF is

\begin{equation}
    \tilde{F}(x) = \frac{i}{N + 1} \text{ for } x_i \le x \le  x_{i+1},
    \label{eq:edf}
\end{equation}

 \noindent where $\tilde{\cdot}$ indicates an estimate \cite{Coles_2013}. Thus, the test statistic $D_n$ is defined as

\begin{equation}
    D_n = \sup_{1 \leq i \leq N} \left| \tilde{F}(x_i) - F(x_i) \right|
    \label{eq:ks_statistic}
\end{equation}

 Here, $\sup$ refers to the supremum or maximum of the differences between the theoretical CDF and the eCDF \cite{hollander2013nonparametric}. If $D_n$ is significantly larger than the defined significance level, it indicates that the sample data significantly differs from a Gaussian distribution, hence rejecting the null hypothesis. In our implementation we use the \texttt{statsmodels} implementation of this test through the \texttt{statsmodels.stats.diagnostic} module. When applied to a distribution, this provides us a statistic along with a p-value. We use the p-value to determine the significance of the result, as it is directly proportional to $D_n$.

\subsubsection{The Anderson Darling test}\label{AndersonDarling}

The Anderson-Darling (AD) test is a non-parametric goodness-of-fit test{, commonly used in GW research to characterize the quality of the data \cite{Chatziioannou:2019zvs}}. It is a modification of the KS and Cramer-von Mises tests with more sensitivity to differences in the tails of the distribution \cite{ Michael_2025_statsref}.
In the case of the KS test, it compares a theoretical reference CDF against an ECDF of the sample data. Here, the full range of the data is used to calculate the distance function rather than just the largest distance value \cite{Michael_2025_statsref}. Assuming $x_1 \le x_2 \le \cdots \le x_N$ to be sample points from a distribution, the AD statistic distance $A^2$ that assesses the similarity between a theoretical CDF $F(x)$ and an eCDF $\tilde{F}(x)$ \cite{anderson1954test} is

\begin{equation}
    A^2 = N \int_{-\infty}^{\infty} \frac{(\tilde{F}(x)-F(x))^2}{F(x)(1-F(x))}dF(x).
    \label{eq:ad_statistic}
\end{equation}

Note that the denominator acts as a weighting function in favor of the tails with respect to the bulk of the distribution.

We use the \texttt{scipy.stats} implementation of this test, which provides us the statistic along with a set of five critical values and corresponding significance levels, with the critical values for each significant level being pre-computed through Monte-Carlo simulations. We reject the null hypothesis for a given significance level (5\% in this case), when the statistic has a value greater than its corresponding critical value.

\subsubsection{The Jarque-Bera Test}\label{Jarque-Bera}

The Jarque-Bera test\cite{JarqueBera1987} is a goodness-of-fit test derived from the Lagrange Multiplier method. It provides a joint test of the distribution's null hypothesis using its skewness (S) and the kurtosis (K). \textit{Skewness} is defined by the third moment of the distribution and is a measure of asymmetry of a distribution. A skewness of 0 shows a perfectly symmetric distribution, while positive and negative values show a right and left skew, respectively. \textit{Kurtosis}, on the other hand, is the fourth central moment of the distribution, which measures the tails of the distribution, indicating how much of the data is contained in the tails compared to a normal distribution. A normal distribution has a kurtosis of 3, while values greater than 3 and less than 3 indicate heavier and lighter tails, respectively.

The test statistic is computed using the raw skewness and kurtosis as follows:

\begin{align*}
    JB = \frac{n}{6}\left( S^2 + \frac{1}{4}(K - 3)^2 \right) \,\, \text{with } S = \frac{\hat{\mu}_3}{\hat{\sigma}^3},\,\,K = \frac{\hat{\mu}_4}{\hat{\sigma}^4}.
\end{align*}

Here, the general formula for $S$ and $K$ is given by

\begin{equation*}
    \bar\mu_n = \mathbb{E}\left[ \left( \frac{X - \mu}{\sigma} \right)^n \right],
\end{equation*}

\noindent where $n$ is the order of moment $\bar\mu$ being calculated, $X$ is the random variable, $\mu$ is the mean and $\sigma$ is the standard deviation. In the case of the null hypothesis $H_0$, the Jarque-Bera statistic asymptotically follows a $\chi^2$ distribution with two degrees of freedom. Hence, for $H_0$, the statistic  $JB=0$, while $H_1$ posits the rejection of the null hypothesis where $JB \neq 0$.

We use the \texttt{scipy.stats} implementation of this test for this experiment.

\subsubsection{D'Agostino-Pearson's Normal Test}\label{Normal-Test}

The D'Agostino-Pearson's Normal test, also known as D'Agostino's K-squared test \cite{Agostino1973}, is an omnibus test for Gaussianity built upon earlier work given in \cite{Agostino1971}. Note that in this work we label it as Normal test.

This test evaluates normality by combining the sample skewness $S$ and kurtosis $K$\footnote{The original papers for this test use the $\sqrt{b_1}$ and $b_2$ notation to depict the skewness and kurtosis, respectively. We use $S$ and $K$ for readability.} of the distribution to determine its deviation from Gaussianity.

Raw skewness and kurtosis values tend to deviate from normality when the sample sizes are small. Rather than relying on these metrics directly, like in the Jarque-Bera test, they are, instead, transformed into standard normal variables $Z_1(S)$ and $Z_2(K)$ using transformations that are independent of the sample size. Here, $Z_1$ represents the scaled skewness and $Z_2$ captures the kurtosis. The omnibus test statistic $\mathcal{K}^2$ is formed by the aggregation of these transformations,

\begin{equation}
\mathcal{K}^2 = Z_1(S)^2 + Z_2(K)^2.
\end{equation}

Under the null hypothesis, both $Z_1(S)$ and $Z_2(K)$ are approximately normally distributed, and the $\mathcal{K}^2$ statistic follows the $\chi^2$ distribution with two degrees of freedom. For detailed explanations on the computation of $Z_1(S)$ and $Z_2(K)$, jointly refer to the works in \cite{Agostino1971,Agostino1973,Agostino1990}.

The \texttt{scipy.stats} package implementation of this test is used in this experiment.

\section{Results}\label{Results}

\subsection{Performance Analysis of the Gaussianity Tests}\label{Performance_Analysis}

\begin{figure*}[htbp!]   
\centering
\subfloat[True Positive Rates of the tests on glitch realizations taken from L1 during O3a]{\includegraphics[width=\textwidth, keepaspectratio]{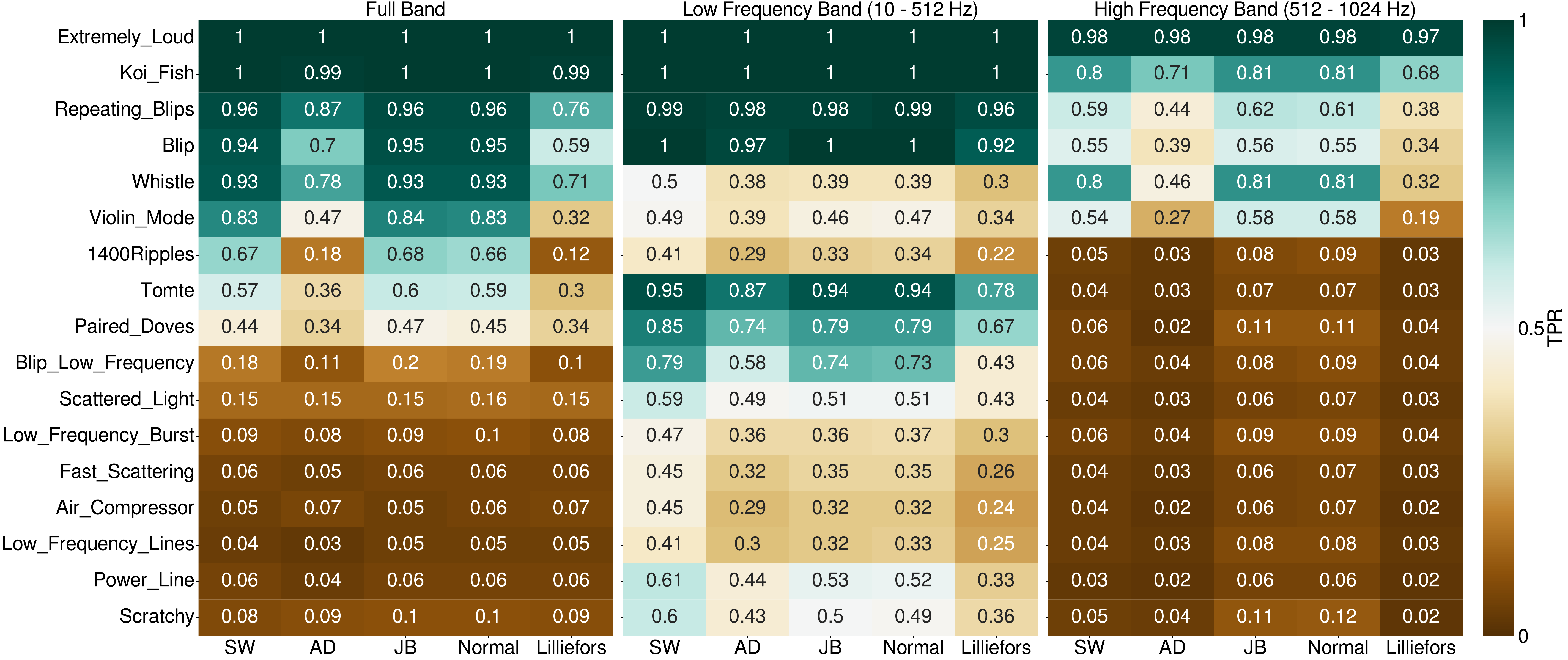}\label{fig:tpr_results}}
\vspace{1em}
\subfloat[True Negative Rates of the tests on Gaussian noise generated using NumPy, simulated noise from L1 based on its PSD reading during O3, and segments of {detector noise} taken from L1 during O3a, found using \texttt{Omicron}.]{\includegraphics[width=0.98\textwidth, keepaspectratio]{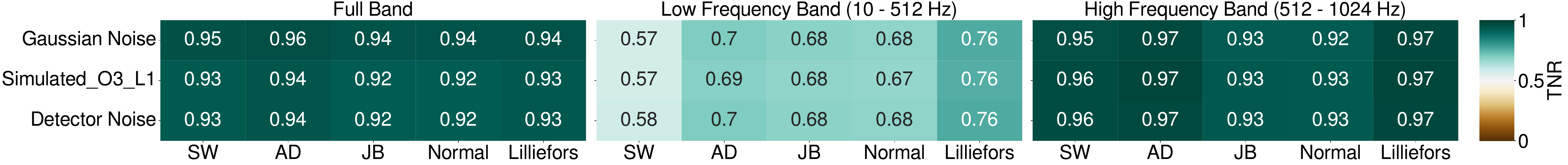}\label{fig:tnr_results}}
\caption[]{Heatmaps showing the true positive and true negative rates of all the tests on various glitch labels alongside the {detector noise} samples. The test labels here are SW = Shapiro-Wilk, AD = Anderson-Darling, JB = Jarque Bera, Normal = D'Agostino-Pearson's Normal Test and Lilliefors = Lilliefors Test. The code for figure~\ref{fig:tnr_results} was authored using suggestions from Claude Opus 5.5, based on author-written code for figure~\ref{fig:tpr_results}. This code was manually reviewed and edited by A.T.M for correctness.}
\label{fig:results_heatmap}
\end{figure*}

In this section, we present the performance of the Gaussianity tests in distinguishing glitches from Gaussian and detector noise in terms of the TPR and TNR metrics defined in section~\ref{Methods}. We also examine how glitch morphology affects the test results, since different glitch morphologies have their power concentrated in different frequency ranges. We evaluate the tests on the full frequency range of the data as well as on the same data band-passed to the $10 - 512$ Hz and $512 - 1024$ Hz ranges. Figure~\ref{fig:results_heatmap} summarizes these results as heatmaps with the TPR for each glitch label shown in \ref{fig:tpr_results} and the TNR for each negative class shown in \ref{fig:tnr_results}. We first discuss the TNR on the negative cases, followed by the TPR for each glitch type, and finally compare the computational costs of the tests.

Before working with real LIGO data, we need to establish a baseline on the behavior of our Gaussianity tests. We achieve this by studying their performance under the null hypothesis $H_0$ with pure Gaussian noise realizations generated using NumPy. Since all the tests are conducted at a significance level of $\alpha = 0.05$, {a test applied to Gaussian data is expected to reject $H_0$ in $5\%$ of the cases}. {We therefore expect a TNR of $1 - \alpha = 0.95$, with minor deviations above or below this value since we are using a finite number of realizations.} We observe that across the full frequency spectrum, $4/5$ tests achieve a TNR of $0.95$ on Gaussian noise, with the exception being the Anderson-Darling test, which has a marginally higher TNR of $0.96$. When these tests are applied to simulated samples from L1, the TNR is slightly lower than in the full-band case but remains fairly high, hovering between $0.92$ and $0.94$. This reduction in TNR could indicate the presence of subtle background non-Gaussianity that would be expected in real-world GW detectors \cite{Nguyen_2021}.

When band-pass filters are applied to our negative samples between $[10 - 512]\,$Hz and $[512 - 1024]\,$Hz, significant differences in performance emerge. An interesting observation here is that the TNR for the high-frequency band remains comparable to, and at times higher than, the values obtained for the full spectrum, ranging from $0.93$ to $0.97$. This is in sharp contrast to the low-frequency band, where all five tests exhibit considerable reduction in the TNR. On the other hand, the similarity between the generated Gaussian noise, simulated O3 noise, and {detector noise} segments over the full frequency range is promising. Since real interferometer noise is not perfectly Gaussian, the performance here indicates that the pre-processing steps have successfully suppressed departures from Gaussianity in the absence of glitches. As a result, the statistical tests rarely reject $H_0$ for the negative cases.

Having established that the statistical tests behave appropriately with the \textit{Gaussian Noise}, \textit{Simulated\_O3\_L1}, and \textit{Detector Noise} classes, we now study their capability in terms of the TPR in the positive class or glitch data set. Across all glitch categories and frequency bands, the Shapiro-Wilk, Jarque-Bera, and D'Agostino-Pearson tests achieve the highest TPR (detection rate), while the Anderson-Darling and Lilliefors tests have the lowest sensitivity. Coincidentally, the last two tests here belong to the ECDF-based family of tests.

In the full frequency spectrum, glitches characterized by high-amplitude departures are perfectly identified across all tests. For example, the Extremely Loud and Koi Fish glitches have a TPR$=1.00$, with the ECDF-based tests showing a slight drop to 0.99. Similarly, Repeating Blips and Blip glitches yield high TPR in the moment and in regression-based tests, but TPR declines in ECDF-based tests, indicating reduced sensitivity.

This discrepancy between the TPR performance of ECDF-based tests and the other families becomes more pronounced for certain glitch labels such as Violin Mode, 1400 Ripples, Tomte, and Paired Doves glitches, which we see exhibiting an intermediate level of TPR in the full frequency range. Looking at Violin Mode glitches, the moment- and regression-based tests have a higher TPR, ranging from $0.83$ to $0.84$, than the ECDF-based tests, which show much lower performance and fail to identify more than half of the glitch samples. This is exacerbated in the case of 1400 Ripples glitches, where the moment and regression-based tests yield a TPR $\sim 0.67$, while the ECDF-based tests yield a TPR $\sim 0.18$ for this glitch. Moment- and regression-based tests show a gradual decrease in TPR for Tomte and Paired Doves glitches, while the ECDF-based tests show a step decline for these morphologies.

Several glitch families remain difficult to distinguish from Gaussian noise in the full frequency range regardless of the tests employed. For example, Scattered Light, Low Frequency Blips, Air Compressor, and Power Line glitches have TPRs hovering below $0.20$. There are several possible reasons for this behavior, such as the glitch characteristics being more localized in the time-frequency domain, the characteristics requiring an observation window $> 1$ second to effectively capture the time-amplitude behavior, or the characteristics being more defined in specific frequency bands.

Moving on to the test results for glitch data with a low-frequency band-pass applied in the $[10 - 512]\,$Hz range, we observe a general increase in the performance of the tests for most of the glitch classes, with Extremely Loud and Koi Fish glitches having a perfect TPR$=1.0$ for all the tests. The TPR of Repeating Blips and Blip glitches closely approaches this result. Some classes that exhibited low TPRs across the full frequency band now show substantial improvements with absolute TPR gains ranging from $0.25$ to $0.46$. For certain classes such as Power Line and Scratchy glitches, the Shapiro-Wilk test yields higher TPR than other tests. There are exceptions to this general rise in performance, mainly for Whistle, Violin Mode, and 1400 Ripple glitches, where TPR degrades, with absolute TPR losses ranging from $0.32$ to $0.61$. An interesting observation, however, is that for 1400 Ripple glitches, the TPR of ECDF-based tests is higher than that of other tests.

For band-passed data in the higher frequencies in range $[512 - 1024]\,$Hz, the opposite behavior is observed. More than half of the glitch classes yield TPR $\sim 0.05$, as most glitches are known to primarily possess low-frequency content. Glitches that showed perfect or close-to-perfect TPR in the full and low-frequency bands now show a significant reduction in their performance, particularly in the case of Blips and Repeating Blips. Whistle and Violin mode glitches show improved TPR compared to the low-frequency band-passed data, while their highest TPR is computed using the full frequency range. This ties closely to their morphologies, as whistle glitches are known to manifest as a ``W" shape in the time-frequency domain, starting at higher frequencies and oscillating between the high and the middle to lower frequencies, while Violin modes can occur at different orders of 500 Hz and above \cite{Glanzer:2022avx}. Extremely loud glitches achieve the highest TPR, closely followed by Koi Fish glitches, which exhibit large-amplitude deviations across all studied frequency bands.

In addition to the above results, we are interested in the computation times of each of the tests over a large number of time series realizations. Since these tests are directly applied to the amplitude distributions, they do not have to deal with the additional overhead of transforming the data into a time-frequency domain representation, so the only computational overhead would stem from the application of the statistical test functions on the data itself. Table \ref{tab:statistic_computation_times} shows the CPU time resulting from these calculations.

\begin{table}[h!]
    \centering
    \begin{tabular}{lr}
    \toprule
    Test & CPU Time (Seconds) \\
    \midrule
    Shapiro-Wilk Test & 38.69 \\
    Jarque-Bera Test & 80.29 \\
    D'Agostino-Pearson's Test & 106.51 \\
    Anderson-Darling Test & 131.47 \\
    Lilliefors Test & 58.44 \\
    \bottomrule
    \end{tabular}
    \caption{{The cumulative CPU time taken for each statistical test process the amplitude distributions of $10^5$ $1$-second time series realizations, sampled at $4096$ Hz. Note that, in comparison with Table \ref{tab:comparison} where the CPU time is in hours, the CPU time here is in seconds.}}
    \label{tab:statistic_computation_times}
\end{table}

Several plausible explanations exist for the way our tests behave on the time series realizations across different frequency bands, none of which are mutually exclusive. We have clearly observed a trend in which the tests have demonstrated the ability to respond to certain glitch morphologies that are known to manifest more at lower or higher frequency bands, as seen in Table \ref{tab:glitch_classes}. The elevated number of false-positive detections on the band-passed negative labels, especially with Gaussian noise and detector noise, undermines the credibility of our tests on both classes under band-pass filtering. We discuss this in detail in Section \ref{Filter_Limitations}. Despite this limitation, it is necessary to examine the band-specific results, as they contain valuable information for a better understanding of how the tests work. Hence, we must study these sub-band results cautiously, not treating them as definitive evidence of detection, but as the possibility of the presence of certain glitch characteristics in the amplitude distribution to which the tests are sensitive.

\section{Discussion}\label{Discussion}

Our results have demonstrated that the effectiveness of conventional tests of Gaussianity strongly depends on the statistical characteristics and frequency content of the glitches under consideration. While the tests perform well for glitches with high-amplitude deviations, the detection power decreases drastically for glitches whose characteristics either primarily manifest in the time-frequency domain or occur over longer time frames than the current observation window of 1-second.

The frequency-dependent results have shown us that restricting the tests to certain frequency bands substantially affects the detection rate, with several glitch types seeming to have better detection rates in frequency bands where they are known to possess higher energy content. However, the same filters, when applied to {realizations of} Gaussian and {detector noise}, have shown us that our results are highly likely to be biased. We must address such limitations before discussing the tests' effectiveness in detail.

\subsection{Limitations Introduced by the Band-Pass Filters}\label{Filter_Limitations}

\begin{figure}[h!]
    \centering
    \includegraphics[width=0.48\textwidth]{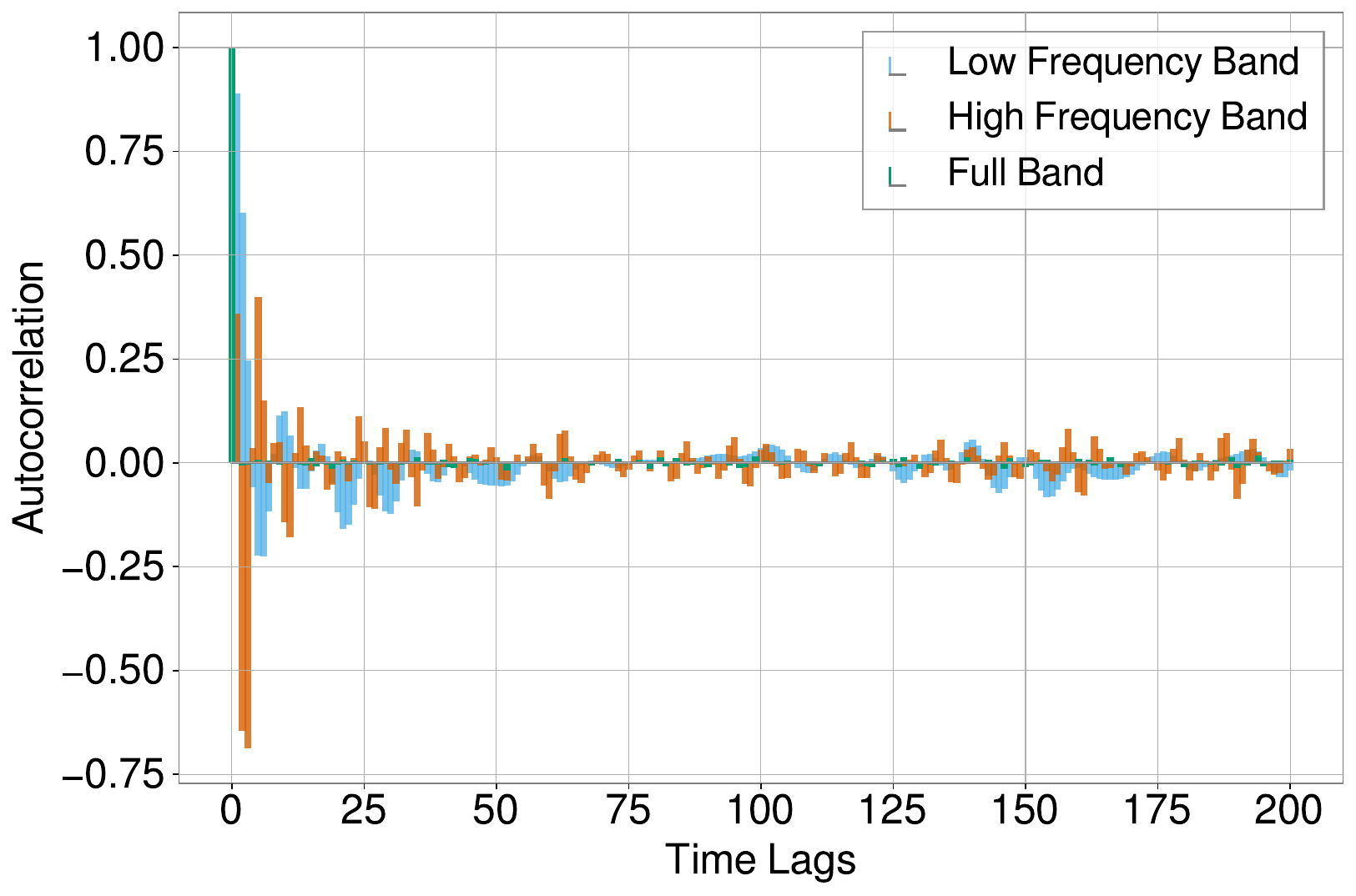}
    \caption{Autocorrelation function plots of a time series with amplitudes sampled from a random Gaussian distribution compared to its low ($10 - 512$ Hz) and high-frequency ($512 - 1024$ Hz) band-pass filtered variants. The oscillations in the low and high frequency bands demonstrate the effects of IIR filters on the data. The code to compute and plot the autocorrelation was initially implemented by A.T.M. using \texttt{statsmodels}, and subsequently changed to be a custom Python function with the help of Microsoft Copilot. The output was validated by comparing the resulting matrix against the \texttt{statsmodels} implementation's output element-wise within a tolerance of $10^{-8}$.}
    \label{fig:acf_gaussian}
\end{figure}

The validity of the null hypothesis in our tests rests on the assumption that the amplitudes of the time series samples are independently and identically distributed (i.i.d). This implies that the data has a stable probability distribution with the individual samples being statistically independent. Any correlation introduced in the data would violate the i.i.d assumption, hence causing an increase in false positives, or Type-1 errors.

Taking a randomly sampled 1-second-long realization of Gaussian noise sampled at 4096 Hz as an example, we study the autocorrelation coefficients across 200 time lags. The autocorrelation function (ACF) plot in Figure \ref{fig:acf_gaussian} shows that the autocorrelation for Gaussian noise exhibits an approximation of a delta function:

\begin{align*}
    \delta_{0,\tau} = 
    \begin{cases} 
    1, & \text{if } \tau = 0 \\ 
    0, & \text{if } \tau \neq 0 
    \end{cases}
\end{align*}

which is to be expected, since a pure Gaussian noise realization will have a negligible interdependence between its constituent data points. The low-frequency and high-frequency band-pass filters induce an oscillatory behavior in the ACF, which gradually dampens and converges to a minimal baseline. This behavior is a consequence of band-pass filtering applied to the data, which in this work was performed using Infinite Impulse Response (IIR) filters \cite{Oppenheim_2009}. These use a feedback loop of the current and previous input samples defined by a recursive linear difference equation,

\begin{equation}
y[t] = \sum_{k=0}^{P} b_k x[t-k] + \sum_{k=1}^{Q} a_k y[t-k].
\label{eq:iir_linear_diff}
\end{equation}

Here, $y[t]$ denotes the filter output at the discrete time index $t$, while $x[t]$ represents the corresponding input signal. The coefficients $b_k$ are the feedforward coefficients and $a_k$ are the feedback coefficients. $P$ and $Q$ denote the feedforward filter order and the feedback filter order, respectively. 

We utilize the unilateral Z-transform\footnote{{The Z-transform can be seen as a generalized form of the Discrete Fourier Transform (DFT). Evaluating it on a unit circle ($r = 1$) yields the DFT of the sequence.}}  to represent the IIR filters in terms of their transfer function $H(z)$, yielding

\begin{align}
  H(z) = \frac{Y(z)}{X(z)} & = \frac{\sum\limits_{k=0}^P b_kz^{-k}}{1 - \sum\limits_{k=1}^Q a_kz^{-k}}.
\end{align}

This transfer function possesses complex conjugate poles at $z_p = r e^{\pm i\omega t}$ within a unit circle ($r < 1$), which, in the time domain, manifests as a dampened sinusoidal response. As a result, the filtering process imparts temporal correlations in the underlying data, thereby violating the i.i.d. assumption and making Gaussianity testing difficult in both lower and higher frequency bands.

We note that this behavior is not specific to IIR filters since Finite Impulse Response (FIR) band-pass filters applied to the same data would also produce a similar oscillatory autocorrelation. This is because the whitened inputs' corresponding filtered output autocorrelation is determined by the autocorrelation of the filter's impulse response, which is oscillatory for any band-pass filter.

When studying the behavior of the tests on low- and high-pass filtered data, taking Gaussian noise as a control, we observe an increased number of false positives across all the tests for the lower frequency band-pass filtered data, while the higher frequency filtered data shows an almost perfect rate of not being detected. A possible explanation for this, aside from the autocorrelation, lies in the impulse response length of the filters.

Low-frequency filters have a relatively long impulse response for slowly varying signals, which means they require many neighboring samples, with each output point depending on several surrounding inputs. The output here would resemble slowly varying trajectories with fewer amplitude variations. This leads to a slower decay in the autocorrelation function. In contrast, higher-frequency filters have shorter impulse responses, due to which the long-range dependence is weaker. Hence, the output fluctuates more rapidly, reducing the correlation length. As a consequence, both the filters' outputs remain Gaussian, but the low-frequency output violates the i.i.d assumption much more severely than the high-frequency output, causing the tests to fail more often.

The main concern this raises is the possibility that the tests accept or reject the null hypothesis due to the consequences of the filters' mechanics rather than the departure from Gaussianity due to the presence of glitches, which compromises the trustworthiness of the results. In the high-frequency band, where the tests are more prone to false negatives, detecting a glitch could indicate that the amplitude variations are extreme enough to overcome the loss of statistical power introduced by the band-pass filter. Not detecting a glitch, on the other hand, could be attributed either to the filtering mechanics or absence of a glitch. Similarly, in the low-frequency band, where false positives would be more prevalent, detecting a glitch could be attributed either to the presence of a glitch or to the filters' mechanics.

\subsection{Interpretation of the Statistical Tests}\label{Results_Interpretation}

We have observed a clear difference in the performance of different test families where the Jarque-Bera, D'Agostino-Pearson, and Shapiro-Wilk tests consistently outperform the Anderson-Darling and Lilliefors tests. This indicates that their fundamental mathematical design affects their sensitivity to non-Gaussian features when analyzed over time series windows of fixed length.

Moment-based tests, namely the Jarque-Bera and D'Agostino-Pearson normal tests, achieve the highest TPRs across all the glitch categories. This most likely stems from the direct evaluation and use of the third and fourth power moments, which heavily penalize extreme outliers in the distributions. As a consequence, the presence of glitches that introduce few but large-amplitude disturbances over a relatively long time window contributes substantial weight to the distribution's tail, dramatically inflating these statistics. Although skewness and kurtosis are not explicitly computed in our work, the high performance of this test family is consistent with this interpretation.

Similar to moment-based tests, the one regression and order statistics test we use, namely the Shapiro-Wilk test, has demonstrated exceptional sensitivity to non-Gaussian features, which could be attributed to its focus on more general departures from Gaussianity across the whole sample.

In stark contrast to these tests, ECDF-based tests, namely  Anderson-Darling and Lilliefors tests, exhibit the lowest sensitivity. Since the most common glitch morphologies occupy a relatively short portion of the time window ranging from a few milliseconds to a few seconds as seen in Table \ref{tab:glitch_classes}, using cumulative integrals could increase the likelihood that localized deviations are averaged out, causing the ECDF metrics to miss mid-to-low-energy glitches more often. This does not necessarily imply that this family of tests is weak. Some of these tests, such as the Anderson-Darling test, have displayed more power in comparative studies of different distributions, such as in the work presented in \cite{Chatziioannou:2019zvs}.

Taking these tests together, we can say that there is a possibility that the statistical nature of glitches is not necessarily arbitrary. The departures from Gaussianity, as interpreted by different test families, could help us build a solid foundation to better understand and isolate such glitches. Devising a precise statistical or machine learning mechanism for this may require a combination of direct analysis of the glitch features alongside such measures of Gaussianity. Judging by the morphologies of the glitches \cite{bahaadini2018machine} and the results of the tests, we can characterize the glitch labels as follows, taking into account the possibility of overlaps among them:

\begin{itemize}
    \item \textbf{Loud Glitches:} These glitches exhibit large deviations from Gaussianity across the frequency spectrum. Extremely Loud glitches, which are caused by major disturbances in the detectors, and Koi Fish glitches, which resemble a fish with the head in the lower frequency end and tail at the higher end~\cite{bahaadini2018machine}, fall into this category. In terms of statistical behavior, this class also has marginal overlap with the loudest Blips and Repeating Blip events. The defining characteristic here is not necessarily a shared glitch morphology or physical origin from the data, but the ability of all five statistical tests to readily identify departures from Gaussianity on the full and low-frequency ranges, with a slightly lower TPR rate at the higher band. This category is therefore the most favorable regime for the Gaussianity-based approach in the time-amplitude domain.
    \item \textbf{Blip-like Glitches:} Blips, Repeating Blips, Low-Frequency Blips, Tomte, and Koi Fish glitches fall into this category, characterized by a vertical teardrop shape in the time-frequency domain spanning a few milliseconds, with most of the glitch content in the low-frequency range. These glitches are linked by their morphological similarity more than by statistical behavior. For example, for Tomte and Low Frequency Blips, our tests identify these glitch types less often across the full frequency band than the others in this family, despite sharing similar morphologies in the frequency domain. The results on the low- and high-frequency bands for these two glitch classes do, however, follow the same pattern as with the rest, having a comparatively higher true positive rate at the lower frequency band than the higher frequency band.
    \item \textbf{Frequency Localized and Oscillatory Glitches:} The defining characteristic of glitches in this group is the stark variation in the performance of Gaussianity tests across the frequency bands alongside the fact that their distribution structure is not necessarily defined by large amplitude deviations, but by their frequency variation over time. Whistle and Violin Mode glitches clearly fit in this category, as they exhibit higher non-Gaussian content over the full frequency range while having considerable lower performance when filtered. There could be an argument for 1400 Ripple glitches to also be included in this classification; however, the tests behave differently in this case, achieving intermediate TPR performance in the full band, a less than half TPR in the lower frequency band, and close to zero in the higher frequency band. We would normally expect the opposite to be true for this label. To be able to include 1400 Ripples in this category, the behavior between $512 - 1024$ Hz should be interpreted with the understanding that its defining frequency structure extends beyond the upper boundary of that range.
    \item \textbf{Narrow Band/ Line-like Glitches:} This group is comprised of Air Compressor, Low Frequency Lines, and Power Line glitches, with a significant overlap with temporally structured glitches. Glitches in this group have a substantial portion of their morphological content restricted to either a single frequency or a narrow frequency range, manifesting as single or multiple persistent lines in the frequency spectrograms. The overall amplitude contribution of these narrow band features embedded in broadband detector noise may be diluted due to the detector's noise floor, causing the glitch realizations to be sufficiently consistent with the Gaussian null hypothesis. Hence, the tests, more often than not, fail to identify these glitches. As a result, these glitches may easily be observed in time-frequency representations without a strong departure in the time-domain amplitude distributions. This is a possible explanation for the low TPR rate over the full band that several members of this family face.
    \item \textbf{Temporally Structured Glitches:} Temporally structured glitches include a broad range of glitches, including Scattered Light, Fast Scattering \cite{Soni_2024}, Low Frequency Burst, Scratchy, and Paired Doves glitches, while overlapping with narrow-band and frequency localized classes such as Low Frequency Lines, Air Compressor and Power Line glitches. This group is based on the important consideration that a substantial portion of information distinguishing these glitches from the background may be encoded over time. This can arise from continuous evolution over time, repetition, oscillation, or a relatively persistent line-like feature instead of isolated spikes in amplitude.
\end{itemize}

\begin{figure*}[htbp!]   
    \centering
    \includegraphics[width=0.9\textwidth, keepaspectratio]{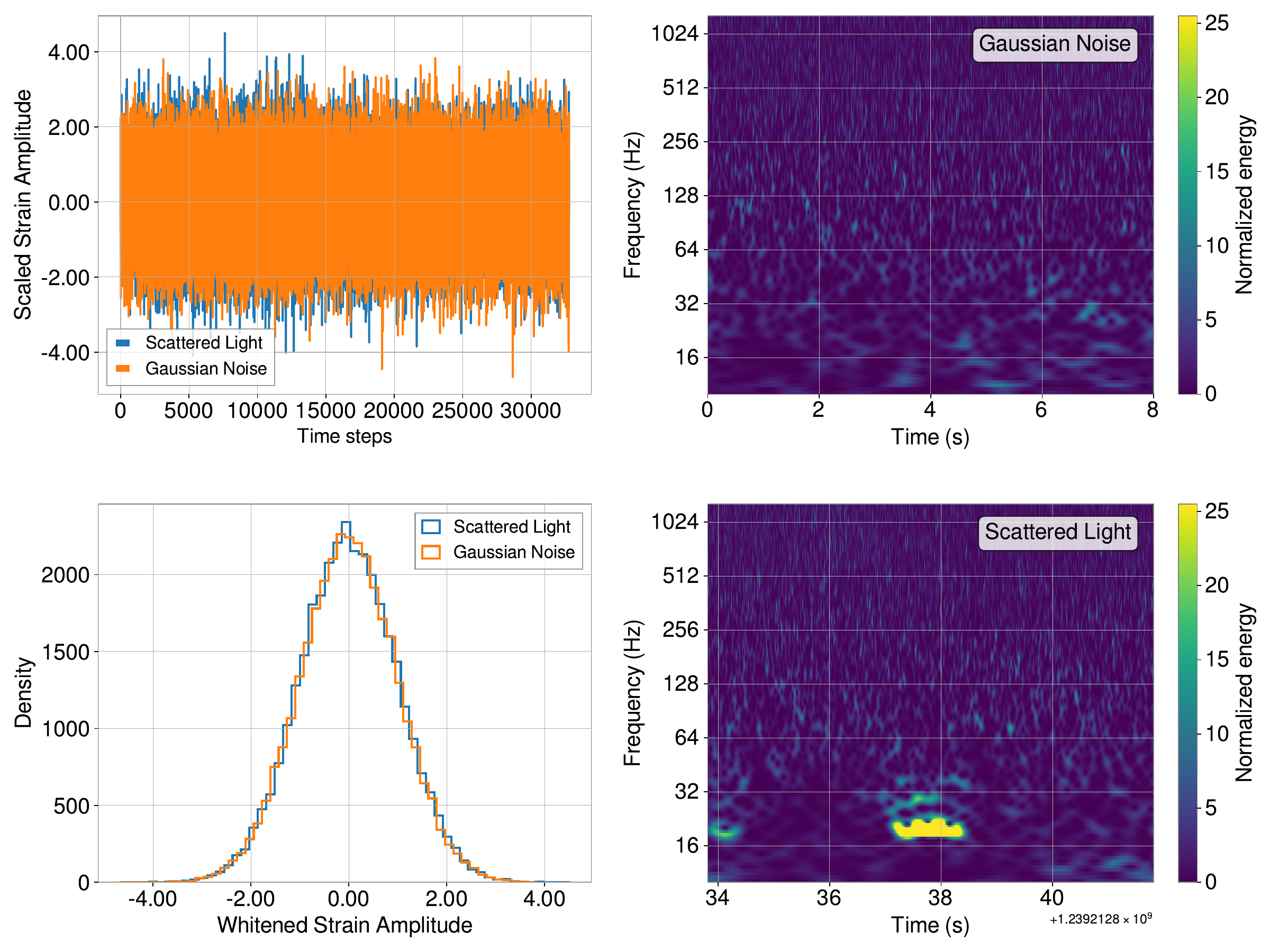}
    \caption{A visual comparison of the time series and amplitude distributions of an example Scattered Light glitch and a randomly generated Gaussian distribution shows that both exhibit strikingly similar features, with their amplitude distributions almost coinciding. The same data, when subjected to Q-transforms as shown on the right-hand side, reveal an energy spike in the $16 - 32$ Hz range for the Scattered Light glitch, despite its time series appearing random. Hence, the amplitude distribution being Gaussian does not guarantee that the time series realization itself does not contain a glitch. The code for this figure was initially generated using Claude Opus 5.5, and was subsequently modified and verified by A.T.M. against the underlying data.}
\label{fig:scattered_light_example}
\end{figure*}

\subsection{Methodological Considerations and Limitations}

While the preceding observations have provided us insight into why the statistical tests respond differently to individual glitch morphologies, their effectiveness is heavily constrained by the tests' underlying mechanisms and the reliability of their implementations based on the sample size.

The first limitation we see in practice arises from the computational constraints of the tests as seen in \ref{ShapiroWilk}. The algorithmic implementations of tests such as the Shapiro-Wilk test in this study are mathematically bound to a fixed upper limit. As a result, rather than applying the test to arbitrarily long detector data realizations, we constrain the analysis window. We choose to use $1$ second of data sampled at $4096\,$Hz, which comfortably lies within this limit. This is an important pain point because extending the observation window would give us a better understanding of morphological information for glitches that occur over longer time frames, the most infamous example being temporally structured glitches such as Scattered Light. To analyze samples longer than $1$ second, we would need to subsample or decimate the time series to keep the sample size within the test's limits. This reduces the time resolution, increasing the likelihood that relevant glitch morphologies are lost.

The second limitation is a fundamental flaw of using Gaussianity testing in the time-amplitude domain, which stems from the mechanism of the tests themselves, especially in the case of temporally structured glitches. Gaussianity tests examine the distribution of sample amplitudes without considering the temporal relationships between neighboring sample points, often rearranging the data in the process. As a consequence, it can be particularly difficult to identify glitches at low SNR, as they may introduce coherent relationships between neighboring samples without strongly perturbing the overall amplitude distribution, yet readily manifest in the frequency domain. Such cases require more sophisticated approaches, such as applying the same tests on the energy distributions in the frequency domain~\cite{liang2026residualtestgravitationalwavetransient} or by studying the autocorrelation of the time series samples~\cite{Vicere_2016}, either in the time-amplitude or frequency domain.

\section{Conclusions}\label{Conclusions}

In this work, we proposed using statistical tests of Gaussianity on the detector strain amplitudes as potential data quality indicators for constructing GW mock data challenges, addressing the question: \textit{Is the given segment of GW time series non-Gaussian?} To address this, we treated each segment of GW time series data as samples from an unknown distribution $D$ and tested the null hypothesis $H_0$ that $D$ is Gaussian, against the alternative hypothesis $H_1$ that $D$ is non-Gaussian, evaluated at significance level $\alpha$. We studied the behavior and performance of five tests: Shapiro-Wilk, Anderson-Darling, Jarque-Bera, D'Agostino-Pearson, and Lilliefors {test, determining their reliability at identifying} different forms of Gaussian and non-Gaussian detector behavior. We evaluated these tests on Gaussian noise generated using NumPy, simulated detector noise based on the PSD of L1 during the O3 run, and time series realizations from L1 during the O3a run containing pure background noise and varied glitch morphologies.

Fixing the significance level at $\alpha = 0.05$, the tests generally achieved the expected TNR of $0.95$ for the simulated datasets, with TNR values staying similarly high, though moderately reduced, for real L1 background noise. This establishes that the tests have a reliable baseline behavior on the full frequency range and can maintain a relatively low false detection rate in the absence of strong glitches.

The usefulness of Gaussianity testing as a data quality measure depends on the morphology and statistical characteristics of the underlying glitch. The Shapiro-Wilk, Jarque-Bera, and D'Agostino-Pearson tests generally achieve the highest detection rates, while the Anderson-Darling and Lilliefors tests were less sensitive to many of the glitch classes. Glitches with prominent amplitude deviations, particularly Extremely Loud and Koi Fish glitches, were detected with the highest reliability. Conversely, several other glitch morphologies remained difficult to detect. Hence, a failure to reject $H_0$ should \textit{not} be interpreted as definite evidence that a realization is free of glitch information, but an indication that its time-domain amplitude distribution does not sufficiently deviate from a Gaussian distribution.

The frequency-band analysis further suggests that the response of the tests depends on the frequency-dependent glitch structure of different glitch morphologies. However, these results are limited by the effects of band-pass filtering, which introduces autocorrelation and can increase the rejection rates even for Gaussian noise. As a result, changes in the detection rate following filtering cannot be attributed exclusively to glitch-related non-Gaussianity and should instead be interpreted with the bias introduced by these filters. 

On a more fundamental level, using Gaussianity alone as a measure of data quality for time-domain data poses a severe limitation. The tests considered here examine the amplitude distribution without explicitly accounting for temporal relationships between the observations. Glitches whose information is encoded through temporal patterns or frequency-localized behavior may remain undetected, especially when the perturbations in the amplitude distribution are weak. In addition to this, the sample-size constraints further limit the time window of data that can be studied, hence limiting the sensitivity to longer-duration glitches.

Overall, Gaussianity tests show promise as useful but selective data quality indicators for GW mock data challenges. They provide a reliable baseline behavior and are particularly sensitive to strong departures in glitch amplitudes. However, the variation of their sensitivity across different glitch morphologies indicates that Gaussianity testing alone cannot identify all the relevant forms of glitch behavior. Future work would hence need to supplement this approach with methods that preserve structural information. Particularly, autocorrelation-based measures such as the Runs test and the Ljung-Box test, which can assess temporally structured deviations in the time domain, paired with frequency-domain analyses for spectrally localized behavior at narrower frequency bands. Combining the amplitude distribution, temporal behavior, and frequency-domain indicators may ultimately provide a more robust comparison between ideal detector behavior and the presence of glitches.

\section*{Data Availability Disclosure}

The data supporting the findings of this work are not publicly available in the exact format used. The data was accessed using restricted LIGO Scientific Collaboration resources. The LIGO Livingston (L1) strain data from the first half of the third observing run (O3a) were retrieved from the \texttt{L1:DCS-CALIB\_STRAIN\_C01} channel at a sampling rate of 4096~Hz via the LIGO Network Data Server (NDS), using the \texttt{TimeSeries.fetch()} method from \cite{gwpy}. Access to this service requires LIGO--Virgo--KAGRA (LVK) collaboration credentials (SciTokens) and is governed by the LVK data management policy; the data, therefore, cannot be redistributed by the authors. The authors can share the data products resulting from this research upon request.

Publicly released O3a strain data from the same detector, derived from the same calibrated strain, together with the associated data-quality segment flags, are openly available from the Gravitational-Wave Open Science Center (GWOSC) \cite{Abbott_2023}, and can be retrieved with GWpy using \texttt{TimeSeries.fetch\_open\_data()}. The Gravity Spy glitch classifications used to construct the positive class are publicly available \cite{Glanzer:2022avx}, and the O3 L1 power spectral density used to generate the Simulated O3 L1 dataset is available at \url{https://dcc.ligo.org/LIGO-T2000012/public}. 

The code used to generate the simulated datasets, apply the Gaussianity tests, and produce the results in this work, along with the GPS times of the analyzed glitch and noise segments, is openly available at~\url{https://github.com/ashishmathew0297/gaussianity-testing-for-real-gw-data}.

\section*{Conflict of Interest Statement}

The authors declare no conflict of interest.

\section*{AI Use Disclosure}

The AI tools used in this manuscript are Claude Opus 5.5, Microsoft Copilot (student), and ChatGPT (free tier). The free and student tier tools assign the underlying model automatically, so the specific model versions for each interaction could not be recorded. These tools were used to brainstorm during the study, debug and draft python code, suggest improvements in the wording and grammar of author-written text, and assist with mathematical derivations.

All edits and code outputs from AI tools were treated as suggestions, and the original text and associated code for the manuscript was written out by the authors. Suggested edits from AI models were reviewed and edited for scientific correctness, and to avoid bias. AI generated code and bug fixes were manually reviewed, edited and tested against the expected results before being used.

\begin{acknowledgments}

The authors would like to thank Siddharth Soni and Andrew Lundgren for their careful review of the manuscript, and Derek Davis and Joël Karel for their useful comments. A.T.M. is supported by the Department of the Navy, Office of Naval Research under ONR award number N00014-25-1-2315. M.L. is supported by the research program of the Netherlands Organization for Scientific Research (NWO). S.C. is supported by the National Science Foundation under Grant No. PHY-2309332. The authors are grateful for computational resources provided by the LIGO Laboratory and supported by the National Science Foundation Grants No. PHY-0757058 and No. PHY-0823459. This research has made use of data or software obtained from the Gravitational Wave Open Science Center (gwosc.org), a service of the LIGO Scientific Collaboration, the Virgo Collaboration, and KAGRA. This material is based upon work supported by NSF's LIGO Laboratory, which is a major facility fully funded by the National Science Foundation, as well as the Science and Technology Facilities Council (STFC) of the United Kingdom, the Max-Planck-Society (MPS), and the State of Niedersachsen/Germany for support of the construction of Advanced LIGO and construction and operation of the GEO600 detector. Additional support for Advanced LIGO was provided by the Australian Research Council. Virgo is funded, through the European Gravitational Observatory (EGO), by the French Centre National de Recherche Scientifique (CNRS), the Italian Istituto Nazionale di Fisica Nucleare (INFN) and the Dutch Nikhef, with contributions by institutions from Belgium, Germany, Greece, Hungary, Ireland, Japan, Monaco, Poland, Portugal, Spain. KAGRA is supported by the Ministry of Education, Culture, Sports, Science and Technology (MEXT), Japan Society for the Promotion of Science (JSPS) in Japan; the National Research Foundation (NRF) and the Ministry of Science and ICT (MSIT) in Korea; Academia Sinica (AS) and the National Science and Technology Council (NSTC) in Taiwan.
\end{acknowledgments}

\bibliography{biblio.bib}
\bibliographystyle{ieeetr}

\clearpage
\onecolumngrid

\appendix
\section{Origin of Filter-Induced Oscillations in IIR and FIR Filters}\label{app:expectation}

Here we derive the impulse responses of infinite impulse response (IIR) and finite impulse response (FIR) filters to show the origin of the oscillatory behavior introduced by the filtering discussed in section~\ref{Discussion}. These derivations were carried out by hand following references~\cite{Oppenheim_2009, Proakis_2006}. ChatGPT was used to assist with and check the intermediate steps and all the results were independently verified by A.T.M.

\subsection{Impulse Response of IIR Filters}

Each output sample of an IIR filter depends on the past and present samples of both the input and the output. Mathematically,
\begin{equation}
    y[n] = \sum\limits_{k=0}^{M} b_k\, x[n - k] + \sum\limits_{k=1}^{N} a_k\, y[n - k]
    \label{iir_output}
\end{equation}

\noindent where $x[n]$ and $y[n]$ are the input and output signals at time step $n${, and $N$ is the order of the filter.} $b_k$ and $a_k$ are  feedforward and feedback coefficients at $k$, respectively.
To study the effects of this recursion on the outputs, we make use of the bilateral z-transform
\begin{equation}
    X(z) = \sum\limits_{n=-\infty}^{\infty}x[n]z^{-n},
    \label{eq:z_transform}
\end{equation}

\noindent where $z = re^{j\omega}$ is a continuous complex variable. The z-transform is a generalization of the discrete-time Fourier transform (DTFT), which can be recovered by evaluating $X(z)$ on the unit circle $z = e^{j\omega}$.
Applying this transform to a sequence delayed by $k$ time steps, we get
\begin{equation}
    \mathcal{Z}(x[n - k]) = \sum\limits_{n = -\infty}^{\infty} x[n-k]z^{-n} \quad\Rightarrow\quad \mathcal{Z}(x[n - k]) = z^{-k} \sum\limits_{m = -\infty}^{\infty} x[m]z^{-m} \quad\Rightarrow\quad \mathcal{Z}(x[n - k]) = z^{-k} X(z)
    \label{eq:z_shift}
\end{equation}

\noindent where we have substituted $m = n - k$. Applying the z-transform identities from equations \eqref{eq:z_transform} and ~\eqref{eq:z_shift} to equation~\eqref{iir_output}, and solving for the ratio of the output to input, we obtain the filter's transfer function as follows 
\begin{align}
  Y(z) = X(z)\sum\limits_{k=0}^M b_kz^{-k} + Y(z)\sum\limits_{k=1}^N a_kz^{-k} \quad\Rightarrow\quad
  &Y(z)\left[ 1 - \sum\limits_{k=1}^N a_kz^{-k} \right] = X(z)\sum\limits_{k=0}^M b_kz^{-k} \notag \\
  \Rightarrow\quad &H(z) = \frac{Y(z)}{X(z)} = \frac{\sum\limits_{k=0}^M b_kz^{-k}}{1 - \sum\limits_{k=1}^N a_kz^{-k}}
\label{eq:IIR_transfer_function}
\end{align}

The numerator describes the direct contribution of the input to the output, and the denominator describes the feedback from the previous output samples. The poles of $H(z)$ determine the natural modes of the filter, and hence the nature of the impulse response.
Since higher order IIR filters can be built from second order filters connected in series, it is sufficient to consider a second-order IIR filter,
\begin{equation}
    H(z) = \frac{ b_0 + b_1z^{-1} + b_2z^{-2}}{1 - a_1z^{-1} - a_2z^{-2}}.
    \label{eq:iir_transfer_2order}
\end{equation}

The poles satisfy
\begin{equation*}
    1 - a_1 z^{-1} - a_2 z^{-2} = 0 \quad \Rightarrow  \quad z^2 - a_1 z - a_2 = 0, \quad \Rightarrow  \quad z = \frac{a_1}{2} \pm \frac{\sqrt{a_1^2 + 4a_2}}{2}
\end{equation*}

If $a_1^2 + 4a_2 \geq 0$ the poles are real and the impulse response is a sum of decaying exponentials without any oscillation. In the case of $a_1^2 + 4a_2 < 0$, the poles are a complex conjugate pair:
\begin{equation}
    p_{1,2} = \frac{a_1}{2} \pm j\,\frac{\sqrt{-(a_1^2 + 4a_2)}}{2} = r e^{\pm j\omega_0},
    \label{iir_poles}
\end{equation}

\noindent The denominator in equation \eqref{eq:iir_transfer_2order} can be rewritten and factored at the poles from equation~\eqref{iir_poles} as
\begin{equation*}
    \left(1 - p_1 z^{-1}\right)\left(1 - p_2 z^{-1}\right) \quad
    \Rightarrow \quad \left(1 - re^{j\omega_0} z^{-1}\right)\left(1 - re^{-j\omega_0} z^{-1}\right)  \quad
    \Rightarrow \quad 1 - 2r\cos(\omega_0)\, z^{-1} + r^2 z^{-2}.
\end{equation*}

The zeros of $H(z)$ are determined by the coefficients $b_k$, which affect the amplitudes and phases of the modes. They have no effect on oscillation frequency or decay rate of the filter, except for the case where a zero coincides with and cancels a pole. Hence, we can set the numerator to be equal to $1$ without changing the frequency or oscillation decay:
\begin{equation}
    H_0(z) = \frac{1}{1 - 2r\cos(\omega_0)\, z^{-1} + r^2 z^{-2}}.
    \label{eq:iir_transfer_substituted}
\end{equation}

By definition, the impulse response is the output obtained for an impulse input $x[n] = \delta[n]$. Since $X(z) = 1$ in this case, we can say that $Y(z) = H_0(z)$ and
\begin{equation}
 h_0[n] = \mathcal{Z}^{-1} \{ H_0(z) \} 
    \quad \Rightarrow \quad  h_0[n] = \mathcal{Z}^{-1} \left\{\frac{1}{(1 - re^{j\omega_0}z^{-1})(1 - re^{-j\omega_0}z^{-1})}\right\}.
    \label{eq:iir_impulse_response}
\end{equation}

To evaluate $h_0[n]$ for equation~\eqref{eq:iir_transfer_substituted}, we will need to decompose the fraction term in \eqref{eq:iir_impulse_response} it into partial fractions, 
\begin{equation*}
    H_0(z) = \frac{C_1}{1 - re^{j\omega_0} z^{-1}} + \frac{C_2}{1 - re^{-j\omega_0} z^{-1}}, \quad \Rightarrow  \quad 1 = C_1\left(1 - re^{-j\omega_0} z^{-1}\right) + C_2\left(1 - re^{j\omega_0} z^{-1}\right).
\end{equation*}

By equating the coefficients here, we get
\begin{equation}
     C_1 + C_2 = 1 \notag , \quad C_1 e^{-j\omega_0} + C_2 e^{j\omega_0} = 0 \quad \Rightarrow  \quad C_1 = \frac{e^{j\omega_0}}{2j \sin(\omega_0)}, \qquad C_2 = -\frac{e^{-j\omega_0}}{2j \sin(\omega_0)} \quad \text{ solved for } \sin(\omega_0) \neq 0
\end{equation}

Hence,
\begin{equation}
    H_0(z) = \frac{e^{j\omega_0}}{2j\sin(\omega_0)}\,\frac{1}{1 - re^{j\omega_0} z^{-1}} 
    - \frac{e^{-j\omega_0}}{2j\sin(\omega_0)}\,\frac{1}{1 - re^{-j\omega_0} z^{-1}}.
    \label{eq:iir_transfer_substituted_2}
\end{equation}

Solving the inverse z-transform for this , we have to use the causal z-transform pair for a sequence $x[n] = a^n u[n]$ where $u[n]$ is the unit step function,
\begin{equation*}
    X(z) = \sum_{n=0}^{\infty} a^n z^{-n} = \sum_{n=0}^{\infty} \left(a z^{-1}\right)^n = \frac{1}{1 - a z^{-1}}, \quad |z| > |a|, \quad \Rightarrow \quad a^nu[n] \xrightarrow{\mathcal{Z}} \frac{1}{1-az^{-1}}.
\end{equation*}

Applying this pair to equation~\eqref{eq:iir_transfer_substituted_2} with $a = re^{\pm j\omega_0}$ gives
\begin{equation}
    h_0[n] = \frac{r^ne^{j(n+1)\omega_0}}{2j \sin(\omega_0)} u[n] - \frac{r^ne^{-j(n+1)\omega_0}}{2j \sin(\omega_0)} u[n] 
    \quad \Rightarrow \quad {h_0[n] = \frac{r^n\sin((n+1)\omega_0)}{\sin(\omega_0)} u[n]}
    \label{eq:iir_impulse_response_solved_1}
\end{equation}

In equation~\eqref{eq:iir_impulse_response_solved_1}, $r^n$ is an exponential damping factor, $\sin((n+1)\omega_0)$ produces the oscillations in the impulse response, and $1/\sin(\omega_0)$ acts as a constant scaling factor. A filter of this form is stable when both the poles lie inside the unit circle $|p_1| = |p_2| = r < 1$. Larger $r$ values lead to a slower decay in the oscillations, while smaller $r$ values cause the oscillations to die out quickly.

For a sampling frequency $f_s$, the oscillation frequency is $f_0 = \omega_0 f_s / 2\pi$, and writing $r^n = e^{-n/(f_s \tau)}$ gives a decay time of $\tau = -1/(f_s \ln r)$. Filters with narrow pass bands or sharp transitions require poles close to the unit circle ($r \to 1$), and therefore ring for longer.

The time-shifted z-transform from \eqref{eq:z_shift} applied to the numerator in the transfer function from equation~\eqref{eq:iir_transfer_2order} gives us an impulse response
\begin{equation}
    h[n] = \sum_{k=0}^{2} b_k\, h_0[n-k].
    \label{eq:iir_numerator_response}
\end{equation}

Each term here is a damped sinusoid with the same $r$ and $\omega_0$. Summing up sinusoids at a common frequency gives us a sinusoid at the given frequency as a result. Hence, for $n \geq 2$, we get
\begin{equation*}
    h[n] = A\, r^n \sin\left((n+1)\omega_0 + \phi\right).
\end{equation*}

Here $A$ is the amplitude and $\phi$ is the phase, both of which depend on the coefficients $b_k$. Hence, the poles determine frequency and decay of the oscillations for every filter type, while the zeros set their amplitude and phase. Higher order IIR filters superpose such damped sinusoids, one for each complex-conjugate pole pair.

\subsubsection{Low-Pass IIR Filters} \label{iir_lp}

The type of the second-order IIR filter is determined by the coefficients of the numerator $b_0$, $b_1$, and $b_2$ in equation~\eqref{eq:iir_transfer_2order}. The gain of the filter at frequency $\omega$ follows from setting $z = e^{j\omega}$. At the lowest frequency, $\omega = 0$, we have $z = 1$, and at the highest frequency, $\omega = \pi$, we have $z = -1$, such that
\begin{equation}
    H(1) = \frac{b_0 + b_1 + b_2}{1 - a_1 - a_2}, \qquad H(-1) = \frac{b_0 - b_1 + b_2}{1 + a_1 - a_2}.
    \label{eq:iir_numerator_values}
\end{equation}

A low-pass filter should allow $\omega = 0$ and reject $\omega = \pi$, so the numerator should vanish at $z = -1$. Rewriting the numerator in terms of its two zeros, $q_1$ and $q_2$,
\begin{equation*}
    b_0 + b_1 z^{-1} + b_2 z^{-2} = b_0\left(1 - q_1 z^{-1}\right)\left(1 - q_2 z^{-1}\right).
\end{equation*}

A simple example that satisfies this is a Butterworth low-pass filter designed using the bilinear transform. This places both the zeros at $z = -1$. Hence, setting $q_1 = q_2 = -1$ gives
\begin{equation}
    b_0\left(1 + z^{-1}\right)^2 = b_0 + 2b_0 z^{-1} + b_0 z^{-2},
\end{equation}

so that $b_1 = 2b_0$ and $b_2 = b_0$. On the unit circle, the magnitude of this numerator is
\begin{equation*}
    \left|b_0\left(1 + e^{-j\omega}\right)^2\right| = 4b_0\cos^2\left(\frac{\omega}{2}\right).
\end{equation*}

This value decreases smoothly from $4b_0$ at $\omega = 0$ to zero at $\omega = \pi$. For the gain to be equal to one at $\omega = 0$, $H(1) = 1$ fixes $b_0 = (1 - a_1 - a_2)/4$. Substituting the coefficients formed by this into equation~\eqref{eq:iir_numerator_response}, we get
\begin{equation*}
    h_{\text{LP}}[n] = b_0\left(h_0[n] + 2h_0[n-1] + h_0[n-2]\right).
\end{equation*}

Each term here is a copy of $h_0[n]$ delayed by $0$, $1$, or $2$, all of which oscillate at $\omega_0$ and decay as $r^n$.

\subsubsection{High-Pass IIR Filter}\label{iir_hp}

High-pass IIR filters reject the lowest frequency, $\omega = 0$, corresponding to $z = 1$. Taking the numerator value from $H(1)$ in equaation~\eqref{eq:iir_numerator_values}, since low frequencies must be blocked, it must be equal to zero at $z = 1$, hence
\begin{equation*}
    b_0 + b_1 + b_2 = 0
\end{equation*}

Rewriting the numerator in terms of its zeros $q_1$ and $q_2$ such that $q_1 = q_2 = 1$, we get
\begin{equation*}
    b_0\left(1 - z^{-1}\right)^2 = b_0\left(1 - 2z^{-1} + z^{-2}\right).
\end{equation*}

Here, $b_1 = -2b_0$ and $b_2 = b_0$, which gives us the impulse response
\begin{equation*}
    h_{\text{HP}}[n] = b_0\left(h_0[n] - 2h_0[n-1] + h_0[n-2]\right).
\end{equation*}

Similar to the low-pass filter, this is also a sum of delayed copies of $h_0[n]$, which oscillates at $\omega_0$ and decays as $r^n$.

\subsubsection{Band-Pass IIR Filters}

The simplest form of a second-order band-pass filter is one with zeros at $z = \pm 1$, which rejects both the lowest and highest frequencies, with the poles at angles $\pm\omega_0$ corresponding to the center frequency of the pass band. This changes the numerator in equation~\eqref{eq:iir_transfer_2order} to
\begin{equation*}
    b_0\left(1 - z^{-2}\right).
\end{equation*}

For $n \geq 2$, the impulse response is
\begin{equation*}
    h_{\text{BP}}[n] = b_0\left(h_0[n] - h_0[n-2]\right)
\end{equation*}

Taking the value of $h_0$ from equation~\eqref{eq:iir_impulse_response_solved_1} and taking the case where $r \to 1$, we can solve the above impulse response to get
\begin{equation*}
    h_{\text{BP}}[n] \approx 2 b_0\, r^n \cos(n\omega_0).
\end{equation*}

This filter rings at the center frequency of the pass band. From the assumption of the poles being close to a unit circle, the bandwidth of the filter in Hz would be $\Delta f \approx (1 - r) f_s / \pi$ giving us the decay time
\begin{equation*}
    \tau \approx \frac{1}{\pi \Delta f}.
\end{equation*}

Hence, narrower pass bands ring for longer.

\subsection{Impulse Response of FIR Filters}

In FIR filters, the output samples are weighted sums of the most recent input samples, given by
\begin{equation}
    y[n] = \sum\limits_{k=0}^{N} b_k x[n - k]
    \label{eq:fir_difference_equation}
\end{equation}

\noindent with the corresponding transfer function
\begin{equation*}
    H(z) = \frac{Y(z)}{X(z)} = \sum\limits_{k = 0}^{M} b_k z^{-k}
\end{equation*}

Taking an impulse input $x[n] = \delta[n]$ and substituting it in equation~\eqref{eq:fir_difference_equation}, we get the following impulse response
\begin{equation}
    h[n] = \sum\limits_{k = 0}^{M} b_k \delta[n - k].
\end{equation}

Here, $h[n] = b_n$ for $0 \leq n \leq M$ and $h[n] = 0$ otherwise. The impulse response is hence, directly determined by its coefficients, and the oscillatory behavior depends on how the coefficients are designed for each filter type.

The coefficients for each filter type are derived using the ideal frequency response $H_d(e^{j\omega})$. The resulting ideal impulse responses $h_d[n]$ are infinite in length and non-causal. Hence, to create a practical filter, $h_d[n]$ is truncated to $M+1$ samples and centered at its peak. This shortens the response but does not affect the filter's oscillatory nature.

\subsubsection{Low-Pass FIR Filters}

The frequency response of an ideal low-pass FIR filter with a cutoff frequency $\omega_c$ is
\begin{equation*}
    H_d(e^{j\omega}) =
    \begin{cases}
        1, & |\omega| < \omega_c, \\
        0, & \omega_c < |\omega| \leq \pi.
    \end{cases}
\end{equation*}

Taking the inverse DTFT, we obtain the impulse response
\begin{equation*}
    h_d[n] = \frac{1}{2\pi}\int_{-\pi}^{\pi} H_d(e^{j\omega})\, e^{j\omega n}\, \mathrm{d}\omega \notag \quad\Rightarrow\quad h_d[n] = \frac{1}{2\pi}\int_{-\omega_c}^{\omega_c} e^{j\omega n}\, \mathrm{d}\omega.
\end{equation*}

From Euler's identity we can separate out the cosine and sine terms of $e^{j \omega n}$. The sine term is odd in $\omega$ and hence integrates to zero over the symmetric interval. The cosine term integrated over $\omega$ gives
\begin{equation*}
    h_d[n] = \frac{\sin(\omega_c n)}{\pi n}.
\end{equation*}

Treating the case of $n=0$ separately, the impulse response is
\begin{equation}
    h_{\text{LP}}[n] =
    \begin{cases}
    \dfrac{\omega_c}{\pi}, & n = 0 \\[2ex]
    \dfrac{\sin(\omega_ c n)}{\pi n}, & n \neq 0
    \end{cases}
    \label{eq:fir_lp}
\end{equation}

Here, $\sin(\omega_c n)$ produces oscillations at the cutoff frequency, and the factor $1/n$ determines the decay of their amplitude.

\subsubsection{High-Pass FIR Filters}

The frequency response of an ideal high-pass FIR filter with a cutoff frequency $\omega_c$ is
\begin{equation*}
    H_d(e^{j\omega}) =
    \begin{cases}
        0, & |\omega| < \omega_c, \\
        1, & \omega_c < |\omega| \leq \pi,
    \end{cases}
\end{equation*}

This is the complement of the low-pass response $H_{\text{HP}}(e^{j\omega}) = 1 - H_{\text{LP}}(e^{j\omega})$. Taking the inverse DTFT, we get the impulse response
\begin{equation}
    h_{\text{HP}}[n] = \delta[n] - h_{\text{LP}}[n].
\end{equation}

For $n \neq 0$, this is the low-pass response of equation~\eqref{eq:fir_lp} with the opposite sign, hence exhibiting oscillations at $\omega_c$ with a decay of $1/n$.

\subsubsection{Band-Pass FIR Filters}

The frequency response of an ideal band-pass FIR filter with cutoff frequencies $\omega_1$ and $\omega_2$ is
\begin{equation*}
    H_d(e^{j\omega}) =
    \begin{cases}
        1, & \omega_1 < |\omega| < \omega_2, \\
        0, & \text{otherwise}.
    \end{cases}
\end{equation*}

This can be treated as the difference between two ideal low-pass filters with cutoffs $\omega_2$ and $\omega_1$ such that for $n \neq 0$
\begin{equation*}
    h_{\text{BP}}[n] = \frac{\sin(\omega_2 n) - \sin(\omega_1 n)}{\pi n},
\end{equation*}

\noindent where $h_{\text{BP}}[0] = (\omega_2 - \omega_1)/\pi$. Solving this equation using trigonometric identities, this equation becomes
\begin{equation}
    h_{\text{BP}}[n] = \frac{2}{\pi n}\cos\left(\frac{\omega_1 + \omega_2}{2}\, n\right)\sin\left(\frac{\omega_2 - \omega_1}{2}\, n\right).
    \label{fir_bp}
\end{equation}

The cosine term oscillates at the center frequency of the pass band, while the sine term forms an envelope whose width is inversely proportional to the bandwidth. As a consequence, narrower pass bands produce longer lasting oscillations.

\end{document}